\documentclass[aps,prd,twocolumn,superscriptaddress,nofootinbib]{revtex4-2}
\usepackage{amsmath,amssymb,bm,graphicx,microtype}
\usepackage[dvipsnames]{xcolor}
\usepackage[colorlinks=true,linkcolor=blue,citecolor=blue,urlcolor=blue]{hyperref}
\newcommand{\dd}{\mathrm{d}}
\newcommand{\Tr}{\operatorname{Tr}}
\newcommand{\Msun}{M_\odot}
\usepackage{orcidlink}
\usepackage{verbatim}
\begin{document}

\title{Skyrmion-admixed neutron stars: Radial stability and observational constraints}

\author{L.~M.~Becerra \orcidlink{0000-0002-3262-5545}}
\email{laura.becerra@umayor.cl}
\affiliation{Centro Multidisciplinario de F\'isica, Vicerrector\'ia de Investigaci\'on, Universidad Mayor,  Santiago de Chile 8580745, Chile}

\author{A. Castillo \orcidlink{0000-0002-9887-3293}}
\email{ancastillo42@uan.edu.co}
\affiliation{Departamento de F\'isica, Universidad Antonio Nari\~no, Cra 3 Este \# 47A - 15, Bogot\'a Distrito Capital 110231, Colombia}

\author{R.~V.~Lobato \orcidlink{0000-0001-5755-5363}}
\email{lobato@cbpf.br}
\affiliation{Centro Brasileiro de Pesquisas F\'isicas, Rua Dr.\ Xavier Sigaud 150,
22290-180 Rio de Janeiro, RJ, Brazil}

\author{Jos\'e F. Rodr\'iguez-Ruiz\orcidlink{0000-0003-3627-5084}}
\email{jrodriguez154@uan.edu.co}
\affiliation{Departamento de F\'isica, Universidad Antonio Nari\~no, Cra 3 Este \# 47A - 15, Bogot\'a Distrito Capital 110231, Colombia}

\date{\today}

\begin{abstract}
Can a gravitating SU(2) soliton coupled to nuclear matter only through the metric form part of a viable neutron star, that is, one that is radially stable and consistent with current observations? Einstein--Yang--Mills solitons, which have no flat-space counterpart, do not generate viable configurations. In this work, we show that the $B=1$ Skyrme hedgehog, whose size is fixed in flat space and whose topological charge protects it, does generate viable neutron stars. The soliton has anisotropic stress which follows from the action, satisfies all pointwise energy conditions, and propagates no superluminal perturbations. We solve the coupled fluid--soliton radial problem,  and find that the marginal mode, a genuine mixture of both components, coincides with the maximum mass in the tested sequences. Labelling the soliton by its flat-space mass $M_{\rm Sk}$ and size $L_0$, the tracked static branch ends near $M_{\rm Sk}\simeq0.16\,\Msun\,(L_0/\mathrm{km})$. Below this, the soliton lowers the maximum mass by $(1.1$--$1.2)\,M_{\rm Sk}$, contracts a $1.4\,\Msun$ star by up to $0.8$~km, and reduces its tidal deformability by $17$--$20\%$ already for $M_{\rm Sk}\simeq0.04\,\Msun$. A Bayesian analysis of PSR J0740+6620, PSR J0030+0451 and GW170817, marginalised over the equation of state, finds these stars consistent with current data: solitons with masses up to $0.13$--$0.17\,\Msun$, depending on the PSR J0030+0451 hot-spot model, cannot be excluded, and such a soliton lowers the maximum mass by about $0.2\,\Msun$ and the tidal deformability of a $1.4\,\Msun$ star by tens of percent. Current observations therefore allow an admixed Skyrmion that changes the star substantially, not just a vanishing one.
\end{abstract}

\maketitle

\section{Introduction}\label{sec:intro}

Neutron stars (NSs) are the densest material objects known. Their structure encodes the behavior of matter at supranuclear densities together with the strong-field regime of general relativity \cite{lattimer/2004, ozel/2016}. This makes them natural laboratories for hidden sectors that couple to ordinary matter only through gravity: if such a sector contains degrees of freedom able to form macroscopic self-gravitating configurations, these can coexist with nuclear matter and give rise to soliton-admixed NSs, whose global properties are directly constrained by observations.

SU(2) symmetry plays a central role across scales, from the electroweak gauge group of the Standard Model \cite{Salam:1959zz,Glashow:1961tr,Weinberg:1967tq}, to low-energy nuclear physics, where Skyrme introduced topological solitons of an SU(2)-valued field as effective descriptions of baryons \cite{Skyrme1961}. Coupled to gravity, SU(2) fields give rise to two well-studied families of static self-gravitating solitons. The Bartnik--McKinnon solutions of Einstein--Yang--Mills (EYM) theory \cite{Bartnik:1988am} carry no conserved topological charge and are unstable \cite{Straumann:1989tf} (see Ref.~\cite{Volkov:1998cc} for a review). Gravitating Skyrmions of Einstein--Skyrme (ES) theory\footnote{Black holes with Skyrme hair and gravitational Skyrmions were found in Ref.~\cite{Luckock1986}, before their EYM counterparts, but received little attention until they were rediscovered in Ref.~\cite{Droz1991}.} instead carry a conserved baryon number, and their fundamental branch is linearly stable up to a maximal gravitational coupling \cite{Bizon1992}. The topological charge is thus what makes a stable branch of gravitating SU(2) solitons possible.

Which static solitons can coexist with ordinary matter in an astrophysically viable compact object? By viable we mean radially stable configurations compatible with current mass--radius and tidal-deformability bounds. In previous work \cite{Martinez:2024gsj} we showed that EYM theory coupled to baryonic matter does not produce viable NSs at any value of the coupling: the only configurations it admits consist of a very small compact core of baryonic matter surrounded by a vector halo, and none of them resembles an observed NS. The failure is generic to the theory, not a property of a particular parameter regime. It has a simple origin: since Yang--Mills theory has no intrinsic length scale, the size of a Bartnik--McKinnon configuration is set by gravity alone, its compactness is of order unity, and the vector field cannot reside in a NS as a weakly gravitating component. Viable non-Abelian vector-admixed NSs required going beyond EYM to the generalized SU(2) Proca (GSU2P) theory \cite{Martinez:2024gsj}, which was constructed as a vector--tensor extension of gravity propagating three degrees of freedom per color \cite{Allys:2016kbq, GallegoCadavid:2020dho}.

The present work grew out of the question raised by that result: does ES theory coupled to ordinary baryonic matter produce viable NSs within general relativity? ES theory differs from EYM in two respects. Pure Yang--Mills theory is conformally invariant and admits no static solitons in flat space, whereas the Skyrme soliton exists without gravity, with a size $1/(ef)$ fixed by the competition between the quadratic and quartic terms; in addition, the Skyrme soliton carries a conserved topological charge. Without non-minimal couplings to the metric, any difference from the EYM case comes from the matter sector itself, through these two ingredients. The closest construction is that of topological NSs in tensor--multi-scalar theories of gravity with target space $S^3$ \cite{Doneva:2019ltb}, for which a radial stability analysis showed that, for each topological charge, a single branch is stable up to the maximum mass \cite{Doneva:2020csi}. There, however, the scalar belongs to the gravitational sector and the topological configuration is sustained by the matter through a non-minimal coupling. In our model the Skyrme field is a non-gravitational degree of freedom in general relativity, and its soliton exists without the NS.

Since the Bartnik--McKinnon solution is unstable and the gravitating Skyrmion is stable already in vacuum, one might expect the admixed stars simply to inherit these verdicts. This is not guaranteed: the coupling to nuclear matter could stabilise the EYM configuration, or destabilise the Skyrmion and displace the onset of instability away from the maximum mass. The question is therefore whether the vacuum verdict survives the coupling to a realistic fluid, and the coupled radial analysis of this work is designed to answer it.

We therefore consider a hidden sector described by the canonical SU(2) Skyrme model \cite{Skyrme1961,Adkins1983}, minimally coupled to gravity and residing inside an ordinary NS. The Skyrme field admits solitons labelled by an integer baryon-like charge $B$. The $B=1$ hedgehog is topologically protected against decay into radiation and, below a critical gravitational coupling, is linearly stable; it forms a smooth extended configuration whose size is set by the couplings, not a point-like or externally imposed distribution \cite{Bizon1992}. Self-gravitating Skyrmions in vacuum have been studied in detail \cite{Luckock1986,Droz1991,Bizon1992}, but, to our knowledge, not as a component of NSs in general relativity. Dark sectors with an SU(2) flavor symmetry would host such Skyrmions as well \cite{Murayama:2009nj, Hamada:2021oqm}, which also raises the question of whether a gravitating Skyrmion could be part of the dark-matter content of compact stars. We assume that the soliton is already present in the star; its origin, cosmological abundance, formation and capture are outside the scope of this work.

In this work we construct the equilibrium sequences of Skyrmion-admixed NSs, derive and solve the coupled radial perturbation problem to determine their stability, compute their tidal deformability, and determine the range of Skyrme scales compatible with current observational bounds.

The model has a second feature of independent interest. Anisotropic NSs are usually described by imposing a phenomenological closure for the difference between radial and tangential pressures \cite{Bowers1974, Horvat2011}, and stability verdicts can depend on the closure chosen \cite{Doneva2012,Becerra2026}. The hedgehog stress tensor is intrinsically anisotropic, and its anisotropy follows from the action alone. Because the Skyrme field obeys its own field equation, the response of its stress tensor to perturbations of the geometry is determined, not assumed, and the soliton carries an independent degree of freedom in both the radial and the tidal problems. Thus, the Skyrme model could serve as a theoretical laboratory to understand, from first principles, the anisotropy in NSs.

The paper is organised as follows. Section~\ref{sec:model} introduces the action and physical scales, derives the anisotropic stress tensor of the hedgehog, establishes its energy conditions, and presents the structure equations and boundary expansions. Section~\ref{sec:radial} derives the coupled radial perturbation equations and discusses the status of the turning-point criterion. Section~\ref{sec:tidal} treats the static quadrupolar problem and the tidal deformability, where the soliton again carries its own response. Section~\ref{sec:numerics} describes the numerical treatment of these problems. Section~\ref{sec:results} presents the soliton profiles, the stellar sequences and the stability results, followed by the tidal results and observational constraints. Section~\ref{sec:discussion} contains our conclusions. We use MTW conventions, in particular the signature $(-,+,+,+)$; dimensional quantities are stated explicitly, and tildes on densities and pressures denote normalisation by the natural scales of the model.

\section{The model}\label{sec:model}

\subsection{Skyrme sector coupled to a fluid star}\label{sec:action}

We consider Einstein gravity minimally coupled to a Skyrme field and a perfect fluid,
\begin{equation}
S=\int\!\dd^4x\sqrt{-g}\left(\frac{R}{16\pi G}+\mathcal L_{\rm Sk}\right)+S_{\rm fluid},
\label{eq:action}
\end{equation}
where  $\mathcal L_{\rm Sk}$ is the $SU(2)_{D}$-symmetric Skyrme Lagrangian for the hidden-sector,
\begin{align}
\mathcal L_{\rm Sk}=&-\frac{f_{D}^2}{4}\Tr\!\left(\nabla_\mu U\nabla^\mu U^{-1}\right)\nonumber\\
&+\frac{1}{32e_{D}^2}\Tr\!\left[(\nabla_\mu U)U^{-1},(\nabla_\nu U)U^{-1}\right]^2.
\label{eq:LSk}
\end{align}
Here $U$ is an $SU(2)_{D}$ field, $f_{D}$ is the symmetry breaking scale,  $e_{D}$ is the positive hidden-sector coupling, and $S_{\rm fluid}$ is the action of a perfect fluid representing neutron-star matter.
The two sectors, the Skyrme field and the fluid, are coupled only through the metric, so the Bianchi identity splits,
\begin{equation}
\nabla_\mu T^{\mu\nu}_{\rm Sk}=0,\qquad \nabla_\mu T^{\mu\nu}_{\rm fl}=0.
\label{eq:split}
\end{equation}
For static, spherically symmetric configurations we take the line element
\begin{equation}
\dd s^2=-A^2(r)N(r)\,\dd t^2+N(r)^{-1}\dd r^2+r^2\dd\Omega^2,
\label{eq:metric}
\end{equation}
with $N(r)=1-2GM(r)/r$, where $M(r)$ is the  gravitational mass
enclosed within areal radius $r$ and $A(r)$ fixes the lapse. We adopt the
hedgehog ansatz $U=\exp[i\,\bm\sigma\cdot\hat r\,F(r)]$, where
$\bm\sigma$ denotes the Pauli matrices, $\hat r$ the radial unit vector,
and $F$ the chiral-angle profile. The conditions $F(0)=\pi$ and $F(\infty)=0$
select unit topological charge, $B_{D}=1$ \cite{Adkins1983, Bizon1992}. The  fluid is static, with  energy density
$\varepsilon$, pressure $p$, and a barotropic equation of state (EOS),
$p=p(\varepsilon)$.

\subsection{Scales and the coupling plane}\label{sec:units}

We retain the speed of light $c$ explicitly in the definitions below to make the conversion between natural and physical units transparent. We define the dimensionless gravitational coupling for the hidden- sector
$\alpha\equiv4\pi Gf_{D}^2/c^2$, where $[f_{D}^2]=\mathrm{g\,cm^{-1}}$ and  $[e_{D}^2]=\mathrm{g^{-1}cm^{-1}}$. The Skyrme couplings then set natural units  of length, mass and density,
%and pressure,
%
\begin{align}
L_0&=\frac{1}{e_{D}f_{D}},\qquad
M_0=\frac{4\pi f_{D}}{e_{D}}=\frac{\alpha c^2L_0}{G},\nonumber\\
\rho_0&=e_{D}^2f_{D}^4=\frac{\alpha}{4\pi}\frac{c^2}{GL_0^2}.%\qquad %p_0=\rho_0c^2,
\label{eq:units}
\end{align}
We use the dimensionless variables
\begin{equation}
x=\frac{r}{L_0}=e_{D}f_{D}r,\qquad
m(x)=\frac{M(L_0x)}{M_0},\qquad p_0=\rho_0c^2 ,
\label{eq:dimless}
\end{equation}
so that $N(x)=1-2\alpha m(x)/x$. Time in the dynamical equations is measured
in units of $L_0/c$, and the fluid energy density and pressure 
are normalised as
\begin{equation}
\tilde\varepsilon=\frac{\varepsilon}{\rho_0},\qquad {\rm and
}\qquad \tilde p=\frac{p}{\rho_0c^2}.
\label{eq:convert}
\end{equation}
The gravitational mass is $M=M_0m(\infty)$, or
\begin{equation}
\frac{M}{\Msun}=0.6772\;\alpha\left(\frac{L_0}{1\,\mathrm{km}}\right)m(\infty).
\label{eq:mass}
\end{equation}
The star's  surface is at $x=x_R$, where $\tilde p$ vanishes, and its physical
areal radius is $R=L_0x_R$. The density unit is numerically
\begin{equation}
    \rho_0\simeq1.07\times10^{15}\left(\frac{\alpha}{10^{-2}}\right)\,\left(\frac{L_0}{1\mathrm{km}}\right)^{-2}\,
\mathrm{g\,cm^{-3}} \, .
\label{eq:rho0}
\end{equation}
For kilometer-scale solitons and
$\alpha=10^{-3}$--$10^{-2}$ it lies in the range of NS core
densities.
The parameter plane of the hidden-sector is $(\alpha,L_0)$, equivalently
$(f_{D},e_{D})$: the coupling $\alpha$ fixes $f_{D}=\sqrt{\alpha/4\pi}\,c/\sqrt G$ %in CGS units,
%$[f_{D}]=\mathrm{g^{1/2}cm^{-1/2}}$
, and
$L_0$ then fixes $e_{D}=1 / (f_{D}L_0)$.  The mass of the isolated flat-space $B_{D}=1$ Skyrmion scales as $f_{D}/e_{D}$. In terms of the length scale $L_{0}$ and the coupling $\alpha$, the Skyrme mass behaves as 
\begin{equation}
M_{\rm Sk}\simeq 3.9\times10^{-3}
\left(\frac{\alpha}{10^{-3}}\right)\left(\frac{L_0}{1\,\mathrm{km}}\right)\Msun ,
\label{eq:MSk}
\end{equation}
 where astrophysically relevant core masses
$M_{\rm Sk}\sim10^{-3}$--$10^{-1}\,\Msun$ correspond to
$\alpha L_0/\mathrm{km}\sim10^{-3}$--$10^{-1}$. To obtain this scaling, we numerically solve the radial profile of the $B_D=1$ Skyrmion and integrate its dimensionless energy density, obtaining $m(\infty)\simeq5.803$.

In units $\hbar=c=1$, in which $e_D$ is dimensionless, and with $M_{\rm Pl}\equiv G^{-1/2}$ and $\ell_{\rm Pl}\equiv M_{\rm Pl}^{-1}$, these relations read
\begin{align}
f_D&=\sqrt{\frac{\alpha}{4\pi}}\,M_{\rm Pl}
\simeq3.4\times10^{17}\left(\frac{\alpha}{10^{-2}}\right)^{1/2}\mathrm{GeV},
\label{eq:fD}\\
e_D&=\sqrt{\frac{4\pi}{\alpha}}\,\frac{\ell_{\rm Pl}}{L_0}
\simeq\frac{5.7\times10^{-37}}{(\alpha/10^{-2})^{1/2}\,(L_0/\mathrm{km})},
\label{eq:eD}
\end{align}
so that $M_{\rm Sk}L_0=4\pi m(\infty)/e_D^2\simeq72.9/e_D^2$. The coupling $\alpha$ alone fixes $f_D$, while $e_D$ is the ratio of the Planck length to the soliton size.

Throughout, $M_{\rm Sk}$ labels the flat-space soliton mass associated with the couplings, not the gravitating hidden mass realised inside a fluid star.

\subsection{Intrinsic anisotropy of the Skyrme sector}\label{sec:anisotropy}

In the variables of Eq.~\eqref{eq:dimless}, the normalised hedgehog stress tensor is diagonal, $\tilde T^{\mu}{}_{\nu}=\mathrm{diag}(-\tilde\varepsilon_{\rm Sk},\tilde p_{r},\tilde p_{\perp},\tilde p_{\perp})$, with energy density and pressures:
\begin{align}
\tilde\varepsilon_{\rm Sk}&=\frac{u}{2}(1+2s)+s\left(1+\frac{s}{2}\right),\label{eq:rhoSk}\\
\tilde p_r&=\frac{u}{2}(1+2s)-s\left(1+\frac{s}{2}\right),\label{eq:prSk}\\
\tilde p_\perp&=-\frac{u}{2}+\frac{s^2}{2},
\label{eq:ptSk}
\end{align}
where the radial and angular strains are
\begin{equation}
u\equiv NF'^2\ \ge 0,\qquad s\equiv\frac{\sin^2\!F}{x^2}\ \ge 0 ,
\label{eq:us}
\end{equation}
and ${}'=\dd/\dd x$. The anisotropy of the Skyrme field, $\Pi_{\rm Sk}$, then takes the compact form
\begin{equation}
\;\Pi_{\rm Sk}\equiv\tilde p_{\perp}-\tilde p_{r}
=\left(1+s\right)\!\left(s-u\right).
\label{eq:Pi}
\end{equation}
%
%\textcolor{red}{the competition between angular strain $s$ and radial strain $u$.} 
Since $1+s>0$, the sign of the anisotropy is that of $s-u$ alone: radial strain dominance gives radial over-pressure, $\tilde p_r>\tilde p_\perp$, whereas angular strain dominance gives tangential over-pressure, $\tilde p_\perp>\tilde p_r$. 

Equations \eqref{eq:rhoSk}--\eqref{eq:Pi} satisfy the anisotropic conservation identity 
\begin{equation}
\tilde p_{r}'+(\tilde\varepsilon_{\rm Sk}+\tilde p_{r})\!\left(\frac{A'}{A}+\frac{N'}{2N}\right)=\frac{2\Pi_{\rm Sk}}{x}.
\label{eq:consSk}
\end{equation}

\subsection{Energy conditions and causality}\label{sec:energy}

Energy conditions and causal propagation must be checked independently of the existence of a static solution. In the present model, the energy conditions follow directly from the structure of the Skyrme Lagrangian.

Using Eqs.~\eqref{eq:rhoSk}--\eqref{eq:ptSk}, the combinations entering the energy conditions follow
\begin{align}
\tilde\varepsilon_{\rm Sk}-\tilde p_r&=s\left(2+s\right),
&\tilde\varepsilon_{\rm Sk}+\tilde p_r&=u\left(1+2s\right),\nonumber\\
\tilde\varepsilon_{\rm Sk}-\tilde p_\perp&=u\left(1+s\right)+s,
&\tilde\varepsilon_{\rm Sk}+\tilde p_\perp&=s\left(1+u+s\right),
\label{eq:ec}
\end{align}
together with
\begin{equation}
\tilde\varepsilon_{\rm Sk}+\tilde p_r+2\tilde p_\perp=s\left(2u+s\right).
\label{eq:sec}
\end{equation}
Since $u\ge0$ and $s\ge0$, every right-hand side in
Eqs.~\eqref{eq:ec}--\eqref{eq:sec} is non-negative, and so is
$\tilde\varepsilon_{\rm Sk}$. The null, weak, dominant, and strong energy conditions
therefore hold pointwise, for every chiral-angle profile $F(x)$ and at every radius, with no
condition on $f_D$ or  $e_D$.  This is a structural consequence of the
Skyrme Lagrangian. 

We check causality in two steps, first for radial oscillations of the
hedgehog, and then for general perturbations of the $SU(2)_D$ field.
Causality of radial hedgehog fluctuations follows from the reduced dynamics.
Allowing $F=F(t,x)$ while retaining the hedgehog ansatz reduces the normalised
Lagrangian 
to
\begin{equation}
\tilde{\mathcal L}_{\rm Sk}\equiv \frac{\mathcal L_{\rm Sk}}{p_0}
=-\frac12\left(1+2s\right)\partial_\mu F\,\partial^\mu F
-s\left(1+\frac{s}{2}\right).
\label{eq:Ldyn}
\end{equation}
%
%with $s=\sin^2\!F/x^2$. 
The coefficient $1+2s$ is positive and multiplies the radial hedgehog kinetic contraction. The characteristics of this sector therefore coincide with the light cone.

The full $SU(2)_D$ perturbation sector follows from the principal symbol. We express the
Lagrangian in terms of the dimensionless strain tensor
$\mathcal K_{\mu\nu}=J^A_{\ \mu}J^A_{\ \nu}$ and its trace
$\mathcal K=g^{\mu\nu}\mathcal K_{\mu\nu}$, where $J^A_{\ \mu}$ is the field
gradient in orthonormal frames of spacetime and of the SU(2) target space
$S^3$. The index $A$ labels target-space directions, and $i,j$ denote spatial
directions. In this notation, the Lagrangian reads 
$\tilde{\mathcal L}_{\rm Sk}=-\tfrac12\mathcal K-\tfrac14(\mathcal K^2-\mathcal K_{\mu\nu}\mathcal K^{\mu\nu})$.

Consider a static background, $J^A_{\ t}=0$, and a high-frequency perturbation
$\delta J^A_{\ \mu}=\psi^A\xi_\mu$ with polarisation $\psi^A$ and wave covector
$\xi=(\omega,\bm k)$. The second variation of the action is
$\tfrac12\delta^2\tilde{\mathcal L}=\tfrac12\left[\omega^2T(\psi)-S(\psi,\bm k)\right]$,
with
\begin{align}
T&=\psi^2\left(1+\mathcal K^i_{\ i}\right)-|\bm v|^2,\nonumber\\
S&=\psi^2\big[(1+\mathcal K^i_{\ i})k^2-\mathcal K_{ij}k^ik^j\big]-|\bm v|^2k^2+(\bm v\cdot\bm k)^2,
\label{eq:symbol}
\end{align}
where $v_i=\psi_AJ^A_{\ i}$. The Cauchy--Schwarz inequality gives
\begin{align}
T-\psi^2&=\psi^2\mathcal K^i_{\ i}-|\bm v|^2\ge0,\nonumber\\
k^2T-S&=\psi^2\mathcal K_{ij}k^ik^j-(\bm v\cdot\bm k)^2\ge0,\nonumber\\
S-\psi^2k^2&=\psi^2\textstyle\sum_A|\bm J^A\times\bm k|^2-|\bm v\times\bm k|^2\ge0 .
\label{eq:symbolbounds}
\end{align}
The first inequality shows that $T>0$, so the linearised system is hyperbolic.
The other two give $0<\omega^2/k^2\le1$. Hence, for every polarisation,
every propagation direction, and every static profile, perturbations are real
(no gradient instabilities) and never superluminal. The potential and the
curvature of $S^3$ enter only at lower order and do not affect the
characteristics.

For the hedgehog, $J=\mathrm{diag}(\sqrt u,\sqrt s,\sqrt s)$, and evaluating $\omega^2/k^2=S/(k^2T)$ from Eq.~\eqref{eq:symbol} gives $1$ and $(1+s)/(1+u+s)$ (twice) for radial propagation, and $(1+s)/(1+2s)$, $1$ and $(1+u)/(1+u+s)$ for tangential propagation. The radial chiral-angle mode reproduces the reduced result of Eq.~\eqref{eq:Ldyn}, and all speeds satisfy $\omega^2/k^2\le1$.

Finally, we must account for the coupling to gravity and to the fluid. The metric enters the principal part of the Skyrme equations without derivatives, and $T^{\rm Sk}_{\mu\nu}$ contains only first derivatives of the field. The characteristics of the full system are therefore the union of the light cone, the Skyrme cones found above, and the sound cone of the fluid. We stress that the restriction to static backgrounds is essential: about time-dependent backgrounds,
hyperbolicity can fail, although Einstein causality is still protected by the
dominant energy condition \cite{Gibbons2003}.

\subsection{Structure equations}\label{sec:equations}

The independent Einstein equations may be taken as the $tt$ component and the
combination $G^t{}_t-G^r{}_r$. With the fluid variables normalized as in
Sec.~\ref{sec:units}, they read
\begin{align}
m'=&\; x^2\left(\tilde{\varepsilon}_{\rm Sk} +\tilde\varepsilon\right),
\label{eq:meq}
\\
\frac{A'}{A}=&\;\alpha\left[\frac{x(\tilde\varepsilon + \tilde{\varepsilon}_{\rm Sk} +\tilde p+ \tilde{p}_{\rm r})}{N}\right],
\label{eq:Aeq}
\end{align}
supplemented by the Skyrme field equation
\begin{align}
\left[x^2\left(1+2s\right)ANF'\right]'
&=A\sin 2F\left(1+u+s\right),
\label{eq:Feq}
\end{align}
and the hydrostatic equilibrium for the fluid,
\begin{equation}
\tilde p'=-(\tilde\varepsilon+\tilde p)\left[\frac{A'}{A}+\frac{N'}{2N}\right]
=-\,\frac{\alpha (\tilde\varepsilon+\tilde p)\!\left[m+x^3(\tilde p+\tilde p_{r})\right]}{x^2N}.
\label{eq:TOV}
\end{equation}
Note that the fluid feels the \emph{total} radial pressure, so the soliton
reshapes the stellar structure despite the absence of nongravitational coupling,
while conversely the fluid acts on $F$ only through $A$ and $N$ in
Eq.~\eqref{eq:Feq}. Setting $\tilde\varepsilon=\tilde p=0$ recovers the
Einstein--Skyrme system of Refs.~\cite{Luckock1986,Bizon1992,Droz1991}; setting
$F\equiv 0$ recovers the ordinary TOV problem. The tangential pressure
$\tilde p_\perp$ enters only the $\theta\theta$ Einstein equation, which is
redundant by the Bianchi identity. %given Eqs.~\eqref{eq:meq}--\eqref{eq:TOV}.

\subsection{Equation of state}\label{sec:eos}

We describe the EOS of the baryonic component with the
piecewise-polytropic parametrization of \citet{Read2009}, which divides the
rest-mass density  range into $N$ intervals.  Within each interval, spanning from $\rho_{i-1}$ to $\rho_{i}$, the pressure $p$ and energy density $\varepsilon$ are 
\begin{equation}
p=K_i\rho^{\Gamma_i},\qquad
\varepsilon=\left(1+a_i\right)\rho +\frac{p}{\Gamma_i-1},
\label{eq:pwp}
\end{equation}
where $\rho$ is the rest-mass density, 
$K_i$ the pressure normalisation, $\Gamma_i$ the polytropic exponent, and
$a_i$ the energy-density offset in interval $i$.  The squared sound speed %in units of $c^2$%
is $c_s^2\equiv\dd p/\dd\varepsilon$.

The constants $K_i$ and $a_i$ are fixed by requiring continuity of the
pressure and the energy density at the dividing densities $\rho_i$:
\begin{align}
K_{i+1}&=K_i\,\rho_i^{\,\Gamma_i-\Gamma_{i+1}},
\label{eq:Kcont}\\
a_{i+1}&=a_i+\frac{K_i\rho_i^{\,\Gamma_i-1}}{\Gamma_i-1}
-\frac{K_{i+1}\rho_i^{\,\Gamma_{i+1}-1}}{\Gamma_{i+1}-1},
\label{eq:acont}
\end{align}
with $a=0$ in the lowest-density piece.

The crust is held fixed at the four-piece fit to SLy given in
Ref.~\cite{Read2009}, reproduced in Table~\ref{tab:crust}. The core is described
by three pieces with dividing densities fixed at $\rho_1=10^{14.7}$ and
$\rho_2=10^{15}\,\mathrm{g\,cm^{-3}}$. The EOS is then specified by four free parameters, 
\begin{equation}
\left(\log_{10}p_1,\ \Gamma_1,\ \Gamma_2,\ \Gamma_3\right),
\label{eq:pwpparams}
\end{equation}
where $p_1\equiv p(\rho_1)$ in $\mathrm{dyn\,cm^{-2}}$ and $\kappa_1\equiv K_1/c^2=p_1/(c^2\rho_1^{\Gamma_1})$. The crust--core density $\rho_{\rm cc}$ is not independent: continuity of $p$ with the last crust piece gives $\rho_{\rm cc}=(\kappa_{\rm crust}/\kappa_1)^{1/(\Gamma_1-\Gamma_{\rm crust})}$, with $\Gamma_{\rm crust}=1.35692$ and $\kappa_{\rm crust}=3.99874\times10^{-8}$ (Table~\ref{tab:crust}), and we require $2.6278\times10^{12}<\rho_{\rm cc}<\rho_1$ in $\mathrm{g\,cm^{-3}}$.

\begin{table}[t]
\caption{Fixed SLy crust of Ref.~\cite{Read2009}. The tabulated constant is
$\kappa\equiv K/c^2$, in units of $[\mathrm{g\,cm^{-3}}]^{1-\Gamma}$.}
\label{tab:crust}
\begin{ruledtabular}
\begin{tabular}{lcc}
$\rho\ [\mathrm{g\,cm^{-3}}]$ & $\Gamma$ & $\kappa$ \\
\hline
$<2.44034\times10^{7}$   & $1.58425$ & $6.80110\times10^{-9}$\\
$<3.78358\times10^{11}$  & $1.28733$ & $1.06186\times10^{-6}$\\
$<2.62780\times10^{12}$  & $0.62223$ & $5.32697\times10^{+1}$\\
$<\rho_{\rm cc}$         & $1.35692$ & $3.99874\times10^{-8}$\\
\end{tabular}
\end{ruledtabular}
\end{table}

\subsubsection{Reduction to the soliton units}

In the dimensionless variables of Sec.~\ref{sec:units}, Eq.~\eqref{eq:pwp}
becomes
\begin{equation}
\tilde p=\tilde K_i\,\tilde\rho^{\,\Gamma_i},\qquad
\tilde\varepsilon=(1+a_i)\,\tilde\rho+\frac{\tilde p}{\Gamma_i-1},
\label{eq:pwp_dimless}
\end{equation}
with $\tilde\rho=\rho/\rho_0$, and
$\tilde K_i=(K_i/c^2)\,\rho_0^{\,\Gamma_i-1}$. The dividing densities become
$\tilde\rho_i=\rho_i/\rho_0$, and the coefficients $a_i$ are unchanged. Thus $\tilde\varepsilon$ and
$\tilde p$ are directly the quantities appearing in
Eqs.~\eqref{eq:meq}--\eqref{eq:TOV}.

With the EOS expressed in this form, the dimensionless structure equations
\eqref{eq:meq}--\eqref{eq:TOV} depend on $\alpha$ and the dimensionless EOS
parameters \eqref{eq:pwpparams}. The length
scale $L_0$ enters only through the conversion to physical units: 
the mass \eqref{eq:mass}, the radius $R=L_0x_R$, and the rescaling of the physical EOS in Eq.~\eqref{eq:convert}. Consequently, a given dimensionless solution
can be rescaled to any $L_0$ without new integration. 
This rescaling, however, changes the physical EOS, because $\tilde K_i$ and $\tilde\rho_i$ contain $\rho_0\propto\alpha/L_0^2$. If the physical EOS is held fixed while $L_0$ is varied, the dimensionless parameters $\tilde K_i$ and $\tilde\rho_i$ change, and a new integration is required.

This has a structural consequence worth emphasising. For a polytrope of
arbitrary normalisation the dimensionless constant $\tilde K$ would be free,
and could be tuned to place the stellar radius wherever desired. 

For a physical EOS, $\tilde K$ is instead fixed by Eq.~\eqref{eq:convert} once $\rho_0$ is known. In our natural units, $\rho_0$ depends on both hidden parameters, as shown in Eq.~\eqref{eq:units}. Requiring $\rho_0$ to be of the order of nuclear density therefore constrains the combination $\alpha/L_0^2$, while the soliton mass $M_{\rm Sk}$ of Eq.~\eqref{eq:MSk} constrains $\alpha L_0$. Together, these two conditions single out the astrophysically relevant region $\alpha\sim10^{-3}$--$10^{-2}$ and $L_0\sim0.3$--$3\,\mathrm{km}$. By Eqs.~\eqref{eq:fD} and \eqref{eq:eD}, this region corresponds to $f_D\simeq(1$--$3)\times10^{17}\,\mathrm{GeV}$ and $e_D\simeq2\times10^{-37}$--$6\times10^{-36}$, against $e\simeq5.45$ for the nucleon \cite{Adkins1983}.

The reduction \eqref{eq:convert} also supplies an exact check of the entire unit
chain. Setting $F\equiv0$ removes the soliton and leaves an ordinary NS. Its gravitational mass and areal radius in physical units must then be
independent of $\alpha$ and $L_0$, because the only remaining input is the fixed
physical EOS, even though every dimensionless quantity in the
integration changes. This invariance tests both the unit conversion
and the numerical integration.

\subsubsection{Choice of parameters}

The parametrization \eqref{eq:pwpparams} allows us to explore hadronic uncertainties in two ways: by comparing a set of fixed EOS models and by marginalizing over the parameter space.

Named EOS models
are particular points of this four-parameter space, while varying the parameters
directly allows us to explore a broader range of properties without committing to a particular EOS. Both approaches use the same  
implementation. 

 We select SLy, APR4, and MPA1 as anchor EOSs, spanning from soft to stiff nucleonic matter. Their parameters, taken from Table~III of Ref.~\cite{Read2009}, are listed in Table~\ref{tab:anchors}. These models have purely baryonic maximum masses from $2.05$ to $2.46\,\Msun$. We exclude EOS that are already ruled out observationally, in
particular the stiffest models disfavoured by the tidal deformability inferred
from GW170817 \cite{Abbott2017} and those failing to support
$2\,\Msun$ objects \cite{Cromartie2020}.

Finally, $\Gamma_1$ controls the pressure between $\rho_{\rm cc}$ and $\rho_1\simeq1.9\,n_{\rm sat}$, where $n_{\rm sat}$ is the nuclear saturation baryon density. The parametrization of Ref.~\cite{Read2009} imposes no chiral effective-field-theory constraint in this interval, so the pressure at low core density is only weakly restricted. When the hadronic and hidden parameters are varied jointly, this freedom allows a partial degeneracy between $\Gamma_1$ and $M_{\rm Sk}$. The constraints of Sec.~\ref{sec:hard} reduce it.

\begin{table}[t]
\caption{Core parameters of the anchor equations of state, from Table~III of
Ref.~\cite{Read2009}, and the maximum mass of the purely baryonic sequence
computed with our solver ($M_{\rm Sk}=0$). The latter agrees with the maximum
mass implied by the piecewise-polytropic fit of Ref.~\cite{Read2009} to within
$0.1\%$.}
\label{tab:anchors}
\begin{ruledtabular}
\begin{tabular}{lccccc}
EOS & $\log_{10}p_1$ & $\Gamma_1$ & $\Gamma_2$ & $\Gamma_3$ & $M_{\rm max}\ [\Msun]$\\
\hline
SLy  & $34.384$ & $3.005$ & $2.988$ & $2.851$ & $2.048$\\
APR4 & $34.269$ & $2.830$ & $3.445$ & $3.348$ & $2.188$\\
MPA1 & $34.495$ & $3.446$ & $3.572$ & $2.887$ & $2.456$\\
\end{tabular}
\end{ruledtabular}
\end{table} 

\subsection{Boundary expansions}\label{sec:series}
We integrate outward from the center, $x=0$, with initial conditions
\begin{equation}
F(0)=\pi,\qquad  A(0)=A_c,\qquad
\tilde \varepsilon(0)=\tilde \varepsilon_c,\qquad m(0)=0,
\end{equation}
where  $A_c$ is the central value of
the lapse, and $\tilde \varepsilon_c$ is the central fluid energy density. The central fluid pressure $\tilde p_c\equiv\tilde p (0)$ follows from the fluid  EOS. We also define the central slope $b\equiv-F'(0)>0$, which parametrizes the topological soliton.

Regularity requires $m(x)=\mathcal O(x^3)$ and $\tilde p'(0)=0$. The
resulting expansions, verified symbolically and against the numerical
solutions, are
\begin{align}
F&=\pi-bx+f_3x^3+\mathcal O(x^5),\nonumber\\
m&=m_3x^3+\mathcal O(x^5),\nonumber\\
A&=A_c\Big\{1+\tfrac{\alpha}{2}\big[b^2(1+2b^2)+\tilde\varepsilon_c+\tilde p_c\big]x^2\Big\}+\mathcal O(x^4),\nonumber\\
\tilde p&=\tilde p_c-\tfrac{\alpha}{2}(\tilde\varepsilon_c+\tilde p_c)\left(b^4+\tfrac{\tilde\varepsilon_c}{3}+\tilde p_c\right)x^2+\mathcal O(x^4),
\label{eq:series}
\end{align}
with the cubic coefficients of $m$ and $F$ being
\begin{equation}
    m_3=\frac{1}{2}\left[b^2(1+b^2)+\frac{2}{3}\tilde\varepsilon_c\right],
\end{equation}
\begin{multline}
    f_3=\frac{b}{30(1+2b^2)}\Big[2b^2(2+b^2)-3\alpha b^2(3+6b^2+2b^4) \\
-\alpha(5+6b^2)\tilde\varepsilon_c+3\alpha(1+2b^2)\tilde p_c\Big].
\label{eq:f3}
\end{multline}
At the center, the Skyrme energy density and pressures are
\begin{equation}
\tilde\varepsilon_{\rm Sk}(0)=\tfrac32\,b^2(1+b^2),\quad
\tilde p_{r,\rm Sk}(0)=\tilde p_{\perp,\rm Sk}(0)=\tfrac12\,b^2(b^2-1).
\label{eq:Skcenter}
\end{equation}
For $b<1$ the soliton is under radial tension at the center. Even so, the $b^4$ term in the pressure series is non-negative, so the soliton always \emph{steepens} the central pressure gradient of the fluid.

The anisotropy of the Skyrme field vanishes at the center, as required by
regularity, and then grows quadratically,
\begin{equation}
\Pi_{\rm Sk}=(1+b^2)\left(4bf_3+2\alpha b^2m_3-\tfrac{b^4}{3}\right)x^2+\mathcal O(x^4).
\label{eq:Piseries}
\end{equation}
In flat space, the central
anisotropy coefficient is $(1+b^2)b^4(3-6b^2)/[15(1+2b^2)]$, which is negative
for the slope $b\simeq2$ of the $B=1$ soliton. Thus radial strain dominates
near the centre in that limit.

At spatial infinity, we seek a regular, finite-energy, asymptotically flat solution. Finite total mass requires
$\bar m\equiv\lim_{x\to\infty}m(x)<\infty, $
which implies $N\to1$. The normalization of the time coordinate is fixed by setting $A(\infty)=1$. For a finite-energy solution, $F$ must approach a vacuum. Taking
$F\to0$, Eq.~\eqref{eq:Feq} reduces asymptotically to
\begin{equation}
(x^2F')'=2F,
\label{eq:dFSinfinity}
\end{equation}
whose decaying solution is $F\propto x^{-2}$. Defining the tail amplitude by $C\equiv\lim_{x\to\infty}x^2F(x),$
the asymptotic expansion is
\begin{equation}
    F=\frac{C}{x^2}\left(1+\frac{2\alpha\bar m}{x}+\mathcal O(x^{-2}) \right).
\label{eq:Finfinity}
\end{equation}
 Substituting this expansion into Eqs.~\eqref{eq:meq} and~\eqref{eq:Aeq} yields
\begin{align}
m(x)&=\bar m-\frac{C^2}{x^3}+\mathcal O(x^{-4}),\\
A(x)&=1-\frac{\alpha C^2}{x^4}+\mathcal O(x^{-5}).
\label{eq:tail}
\end{align}

Since the soliton extends beyond the fluid surface with this algebraic tail, the
region exterior to the baryonic star %is not vacuum Schwarzschild but 
carries a
residual anisotropic stress. %With $F\simeq C/x^2$ 
Both strains fall as
$u\simeq4C^2/x^6$ and $s\simeq C^2/x^6$, so
$\Pi_{\rm Sk}\simeq-3C^2/x^{6}$, while the integrand of Eq.~\eqref{eq:meq}
falls only as $x^{-4}$, which is what produces the $x^{-3}$ approach of $m$ to
$\bar m$ in Eq.~\eqref{eq:tail}. The baryonic surface is therefore not a
vacuum matching surface; the Skyrme field and its associated stress-energy persist
outside the fluid and only vanish asymptotically.

\section{Radial perturbations}\label{sec:radial}

\subsection{Time-dependent hedgehog}\label{sec:timedep}

To decide whether the stars are stable, we need the full dynamics of radial perturbations, so we allow the metric functions and the profile to depend on time,
\begin{equation}
\dd s^2=-e^{2\nu(t,x)}\dd t^2+e^{2\lambda(t,x)}\dd x^2+x^2\dd\Omega^2,
\label{eq:radmetric}
\end{equation}
where $\nu$ and $\lambda$  are the temporal and radial metric exponents. A subscript $0$ denotes the static background, which is recovered by
$e^{2\nu_0}=A^2N$ and $e^{2\lambda_0}=N^{-1}$. Retaining the hedgehog ansatz
with $F=F(t,x)$ gives the reduced Lagrangian \eqref{eq:Ldyn}, with
$\partial_\mu F\partial^\mu F=-e^{-2\nu}\dot F^2+e^{-2\lambda}F'^2$.
Two features of this Lagrangian control what follows. First, the kinetic
coefficient $1+2s$ depends on the field, so the radial fluctuation of the soliton
propagates with an effective wave impedance that varies through the core. Second, 
the potential term $s(1+s/2)$ is the same object whose competition with the
kinetic term generates the anisotropy \eqref{eq:Pi}. The soliton is therefore a dynamical field with its own restoring force, not a passive anisotropic background.

Varying Eq.~\eqref{eq:Ldyn} with the measure $\sqrt{-g}=e^{\nu+\lambda}x^2$
gives the equation of motion \cite[see also][]{Zajac:2009am,Zajac:2010mu}
\begin{multline}
\partial_t\!\bigl[\left(x^2+2\sin^2\!F\right)e^{\lambda-\nu}\dot F\bigr]
-\partial_x\!\bigl[\left(x^2+2\sin^2\!F\right)e^{\nu-\lambda}F'\bigr]\\
+e^{\nu+\lambda}\sin 2F\left[1+s+\partial_\mu F\partial^\mu F\right]=0 .
\label{eq:Fdyn}
\end{multline}
As a check, setting $\dot F=0$ and using $e^{\nu_0-\lambda_0}=AN$, $e^{\nu_0+\lambda_0}=A$ returns
Eq.~\eqref{eq:Feq} exactly, which fixes the normalisation of
Eq.~\eqref{eq:Ldyn}.  The same Lagrangian gives the stress tensor in the $t$--$x$ block,
\begin{equation}
\tilde T_{ab}^{\rm Sk}=\left(1+2s\right)\partial_a F\,\partial_b F
+g_{ab}\tilde{\mathcal L}_{\rm Sk},\qquad a,b\in\{t,x\},
\label{eq:Tdyn}
\end{equation}
which reproduces Eqs.~\eqref{eq:rhoSk} and \eqref{eq:prSk} in the static limit. Once the profile moves, the stress tensor
acquires the off-diagonal component
\begin{equation}
\tilde T^{\rm Sk}_{tx}=\left(1+2s\right)\dot F F'
\label{eq:Ttx}
\end{equation}
which is a radial momentum flux and the channel through which the soliton communicates with the fluid. The angular pressure instead requires variation of the full strain tensor,
since $s$ itself depends on the angular metric.

\subsection{Linearised system}\label{sec:linear}

To study small oscillations we expand about the static solution with harmonic time dependence,
\begin{align}
F(t,x)&=F_0(x)+\delta F(x)\,e^{i\omega t},\nonumber\\
\nu(t,x)&=\nu_0(x)+\delta\nu(x)\,e^{i\omega t},\nonumber\\
\lambda(t,x)&=\lambda_0(x)+\delta\lambda(x)\,e^{i\omega t},
\label{eq:ansatz}
\end{align}
where $\omega$ is the mode frequency.  The fluid perturbation is described by the Lagrangian displacement $\xi(x)e^{i\omega t}$. The Lagrangian
pressure perturbation is $\Delta\tilde p\equiv\delta\tilde p+\xi\tilde p_0'$,
and the fluid adiabatic index is
$\Gamma_{\rm ad}\equiv[(\tilde\varepsilon+\tilde p)/\tilde p]
\dd\tilde p/\dd\tilde\varepsilon$. Because the baryonic component is a \emph{perfect}
fluid in this model, its perturbation equations are the standard Chandrasekhar
ones \cite{Chandrasekhar1964,BardeenThorneMeltzer}.%; none of the anisotropy terms
%that appear in the matter sector of Refs.~\cite{Becerra2026} are present here.
%The anisotropy enters only through the background %metric and through the soliton
%perturbation.

Linearising Eq.~\eqref{eq:Fdyn} gives the soliton fluctuation equation
\begin{multline}
\omega^2\,\frac{x^2+2\sin^2\!F_0}{AN}\,\delta F
+\left[\left(x^2+2\sin^2\!F_0\right)AN\,\delta F'\right]'\\
=\ \mathcal D[\delta F]\ +\ \mathcal S[\delta\nu,\delta\lambda],
\label{eq:dF}
\end{multline}
where $\mathcal D$ collects the terms in which $\delta F$ appears
undifferentiated, and $\mathcal S$ the terms coming from the metric
perturbations. Both are linear operators with coefficients built from the background solution; the explicit expansion is given in Appendix~\ref{app:radial}.

The metric perturbations are not independent, since they are fixed by the Einstein equations. The $tt$  equation gives
$\delta m$ in terms of the total energy-density perturbation
$\delta\tilde\varepsilon_{\rm tot}=\delta\tilde\varepsilon+
\delta\tilde\varepsilon_{\rm Sk}$. The $tx$ equation is
a momentum constraint, which we write by taking $\xi$ to be the radial coordinate displacement, and  $u^x=e^{-\nu_0}\partial_t\xi$ the radial fluid four-velocity at linear order:
\begin{equation}
\delta\lambda
=\alpha x\left[\left(1+2s_0\right)F_0'\,\delta F
-\frac{\left(\tilde\varepsilon+\tilde p\right)
x}{N}\,\zeta\right], 
\label{eq:mom}
\end{equation}
 with $\zeta\equiv\xi/x$ . This equation makes the coupling explicit: the fluid displacement and the soliton
fluctuation source the same metric function. 
The soliton term is largest across the core, where the chiral-angle profile is steepest, and decays with the algebraic tail outside the star.

Eliminating $\delta\nu$ and $\delta\lambda$ through the constraints leaves a
coupled system for the two genuine degrees of freedom $(\zeta,\delta F)$, which
may be cast as the generalised eigenvalue problem
\begin{equation}
\mathbb L
\begin{pmatrix}\zeta\\ \delta F\end{pmatrix}
=\omega^2\,\mathcal W
\begin{pmatrix}\zeta\\ \delta F\end{pmatrix},
\label{eq:evp}
\end{equation}
where $\mathbb L$ is the spatial linearised operator and $\mathcal W$ the
kinetic-weight operator. Their explicit form, and the first-order system integrated in practice, are given in Appendix~\ref{app:radial}. Unlike the fluid-only perturbation problems of phenomenological closures \cite{Doneva2012,Becerra2026}, the soliton supplies an independent radial degree of freedom. The negative- and zero-frequency modes relevant
to stability obey decaying outer boundary conditions; positive-frequency
soliton perturbations have a scattering continuum; outgoing-wave boundary
conditions define quasinormal resonances rather than normal modes.

\subsection{Boundary conditions and the nature of the spectrum}\label{sec:bcs}

Regularity at the origin requires $\zeta$ finite and $\delta F\sim x$, the
latter because perturbing $b$ in the expansion \eqref{eq:series} shifts $F$ at
order $x$. At the fluid surface, the Lagrangian pressure perturbation must
vanish, $\Delta\tilde p(x_R)=0$.

The outer condition requires care. The Skyrme field here is massless, so a
soliton fluctuation with real $\omega^2>0$ belongs to a scattering continuum.
Quasinormal resonances instead obey outgoing-wave boundary conditions and
have complex frequencies. This does not obstruct the stability analysis, which only requires the modes with $\omega^2\le0$.

For $\omega^2<0$, we write $\omega=i|\omega|$, and at large $x$ Eq.~\eqref{eq:dF} reduces to
\begin{equation}
\delta F''+\frac{2}{x}\,\delta F'-\left(\kappa^2+\frac{2}{x^2}\right)\delta F\simeq0,
\qquad \kappa=\frac{|\omega|}{A_\infty},
\label{eq:dFinfinity}
\end{equation}
where $A_\infty\equiv\lim_{x\to\infty}A_0(x)$ is the asymptotic lapse before
time normalisation. %and $\kappa=|\omega|/A_\infty$ 
Its solutions grow or decay exponentially, so unstable modes must select the decaying solution and are genuine bound states. The onset of instability
at $\omega^2=0$ is therefore a well-posed boundary value problem, with
$\delta F\to0$ algebraically at large $x$, even though the stable branch is
radiative. In practice, we locate the marginal mode directly rather than
tracking $\omega^2$ through positive values.

\subsection{Status of the turning-point criterion}\label{sec:turning}

The turning-point criterion $\partial M/\partial\rho_c>0$ is commonly used to locate the onset of radial instability at the maximum-mass configuration along an equilibrium sequence. Turning-point arguments \cite{Sorkin1982} justify this by relating mass extrema along equilibrium sequences to changes in stability, but only under specific assumptions about the conserved charges and the admissible perturbations. Their application to the coupled fluid--Skyrme system is therefore not automatic.

In the present model the configurations follow from the action
\eqref{eq:action}, and two quantities are conserved. The first is the topological charge of the soliton, $B=1$, which is invariant under continuous deformations. The second is the baryon number of the fluid,
\begin{equation}
N_{\rm b}=4\pi L_0^3\int_0^{x_R}n_0e^{\lambda_0}x^2\,\dd x,
\label{eq:Nb}
\end{equation}
where $n_0$ is the physical baryon-number density. Let $q$ label an
equilibrium family at fixed hidden couplings and EOS. Differentiating the
background equations produces a formal zero-frequency solution.
However, this variation is physically admissible only if it preserves $N_{\rm b}$, requiring
\begin{equation}
\frac{\dd N_{\rm b}}{\dd q}=0.
\label{eq:Nbturn}
\end{equation}
For a cold one-parameter EOS, the first law along the equilibrium family at
fixed $B=1$ is $\dd M=\mu_\infty\dd N_{\rm b}$, with
$\mu_\infty=e^{\nu_0}(\varepsilon+p)/n_0$ the redshifted chemical
potential in mass units, constant through the fluid. Hence the extremum of $N_{\rm b}$ coincides with the extremum of the mass.

These arguments motivate, but do not establish, a coincidence between
the maximum mass and the onset of radial instability. A general proof would require a constrained variational analysis
for the coupled system. We therefore test the coincidence
numerically by solving Eq.~\eqref{eq:evp} on both sides of the
maximum-mass configuration and comparing the zero-frequency condition
with the extrema of $M$ and $N_{\rm b}$. We also verify the first law
along each sequence. The differentiated equilibrium equations and
number-conservation checks are detailed in Appendix~\ref{app:radial}.

\section{Tidal deformability}\label{sec:tidal}

\subsection{Definitions and conventions}\label{sec:tidaldef}

A static external quadrupolar field $\mathcal E_{ij}$ induces in the star a
quadrupole moment $Q_{ij}=-\lambda\mathcal E_{ij}$, quoted through the
dimensionless Love number $k_2$ and tidal deformability $\Lambda$ (distinct
from the radial metric exponent of Eq.~\eqref{eq:radmetric}):
\begin{equation}
k_2=\frac{3}{2}\frac{G\lambda}{R^5},\qquad
\Lambda=\frac{2}{3}k_2\mathcal C^{-5}, 
\label{eq:lovedef}
\end{equation}
where $\mathcal C\equiv GM /R$ is the compactness. Two conventions must be fixed before Eq.~\eqref{eq:lovedef} is meaningful in
the present model. We take $M=M_0\bar m$, the total gravitational mass including
the contribution of the soliton tail out to infinity, and $R=L_0x_R$, the
areal radius of the \emph{baryonic} surface at which $\tilde p$ vanishes.
The topological soliton adds gravitating mass without
extending the fluid surface, so it raises $\mathcal C$. Since $\Lambda$ scales
as $\mathcal C^{-5}$, the resulting shift in $\Lambda$ is amplified well beyond
the corresponding shift in $M_{\rm max}$.

\subsection{Metric perturbation}\label{sec:l2setup}

We consider static, even-parity perturbations of harmonic index $\ell=2$ in
the Regge--Wheeler gauge,
\begin{multline}
\delta(\dd s^2)=\Big[-A^2N\,H_0(x)\,\dd t^2+N^{-1}H_2(x)\,\dd x^2\\
+x^2K(x)\,\dd\Omega^2\Big]Y_{2m}(\theta,\varphi),
\label{eq:l2metric}
\end{multline}
Here $H_0$ and $H_2$ are the temporal and radial metric amplitudes, $K$ is
the angular metric amplitude, and $Y_{2m}$ is a scalar spherical harmonic.
Staticity removes the temporal--radial off-diagonal metric amplitude.

\subsection{The \texorpdfstring{$\ell=2$}{l=2} sector of the hedgehog}\label{sec:l2skyrme}

A quadrupole perturbation breaks the hedgehog symmetry, so we first identify what replaces
it.
We write the
chiral field as
\begin{equation}
U=\cos\tilde F+i\,\bm\sigma\cdot\hat{\bm n}\,\sin\tilde F,
\label{eq:Ugeneral}
\end{equation}
with $\tilde F$ the chiral angle and $\hat{\bm n}$ a unit isovector field. 
 The background is $\tilde F=F_0(x)$, $\hat{\bm n}=\hat r$. A perturbation
deforms both, with $\delta\hat{\bm n}\cdot\hat r=0$ at linear order.

Under parity the chiral field transforms as $U(\bm x)\to U^\dagger(-\bm x)$.
The hedgehog is invariant under this map, and on the perturbations it acts as
$\delta\tilde F(\bm x)\to\delta\tilde F(-\bm x)$ and
$\delta\hat{\bm n}(\bm x)\to-\delta\hat{\bm n}(-\bm x)$. A tangential $\delta\hat{\bm n}$ can be expanded on the two vector harmonics 
\begin{equation}
\Psi^a\equiv\nabla^aY_{2m},\qquad
\Phi^a\equiv\varepsilon^{abc}\hat r^{\,b}\nabla^cY_{2m},
\label{eq:vecharm}
\end{equation}
with $\nabla^a$ the gradient on the unit sphere. Using
$(\nabla^aY_{\ell m})(-\hat n)=(-1)^{\ell+1}(\nabla^aY_{\ell m})(\hat n)$, the
three available structures $\hat r^{\,a}Y_{2m}$, $\Psi^a$ and $\Phi^a$ carry
parities $(-1)^{\ell}$, $(-1)^{\ell}$ and $(-1)^{\ell+1}$ respectively. The
even-parity sector therefore contains exactly two radial functions,
\begin{equation}
\delta\tilde F=\delta F(x)\,Y_{2m},\qquad
\delta\hat{\bm n}=\eta(x)\,\bm\Psi,
\label{eq:l2polar}
\end{equation}
while $\Phi^a$ belongs to the odd-parity problem and decouples\footnote{We use Eq.~\eqref{eq:Ugeneral} rather than a multiplicative parametrisation $U=\exp(i\bm\sigma\cdot\bm\eta)\,U_0$ because the latter mixes the parity sectors. To linear order, $\sin\tilde F\,\delta\hat n^{\,a} =\cos F\,\eta_\perp^a-\sin F\,(\bm\eta\times\hat r)^a $ and since $\bm\eta\times\hat r$ interchanges $\Psi$ and $\Phi$, a perturbation $\bm\eta$ of definite type produces a $\delta\hat{\bm n}$ containing both. The variables $\bm\eta$ are therefore not parity eigenstates and would couple the polar and axial problems. } . Since
$\hat{\bm n}=\bm\pi/|\bm\pi|$ for the unconstrained pion-field coordinate
$\bm\pi=P\hat r+W\hat\theta$, with $\hat\theta$ the polar-angle unit vector
and $P=F+\delta F\,Y_{2m}$, one has
$\eta=W/F$ at linear order. The tilt $\eta$ is therefore singular wherever $F\to0$,
which happens in the exterior tail \eqref{eq:tail}. In the numerical
integration, we  use the
regular variable $W\equiv F\eta$ instead of $\eta$.

\subsection{Structure of the coupled system}\label{sec:l2structure}

Three features distinguish this system from the perfect-fluid problem of Refs.~\cite{hinderer/2008,damour/2009,binnington/2009}. First, the baryonic fluid remains a perfect fluid, so its static
quadrupolar response is the standard one. Perturbed hydrostatic equilibrium
fixes $\delta\tilde p=-\tfrac12(\tilde\varepsilon+\tilde p)H_0$, with
$\delta\tilde\varepsilon=\delta\tilde p\,
\dd\tilde\varepsilon/\dd\tilde p$. 
Unlike the dynamical radial problem, the fluid response follows algebraically once the metric perturbation is known.

Second, the traceless tangential component of the perturbed Einstein equations,
normalised against the coupling $\alpha$ in Eq.~\eqref{eq:Aeq}, reads
\begin{equation}
H_2+H_0=-4\alpha\,\Sigma_{\rm Sk},\qquad
\Sigma_{\rm Sk}=2(1+u)\eta\sin^2\!F,
\label{eq:H0H2}
\end{equation}
where $\Sigma_{\rm Sk}$ is the coefficient of the traceless tensor harmonic
$\nabla_a\nabla_bY_{2m}-\tfrac12\gamma_{ab}\nabla^2Y_{2m}$ in the perturbed
Skyrme stress tensor, with $\gamma_{ab}$ the unit-sphere metric and $\nabla_a$
its covariant derivative.

For a perfect fluid this source vanishes and one recovers $H_2=-H_0$, which is
what reduces the standard treatment to a single master equation\footnote{It differs in relative sign from the $H_0=H_2$ quoted in
Refs.~\cite{hinderer/2008,damour/2009} because those references write the
radial metric perturbation with the opposite sign, $g_{rr}=e^{2\Lambda}
(1-H_2Y_{2m})$, rather than the $(1+H_2Y_{2m})/N$ used here.}.  In the
present model the quadrupolar deformation of $\hat{\bm n}$ distorts the angular
gradients that generate $s=\sin^2\!F/x^2$ in the first place. The source
$\Sigma_{\rm Sk}$ depends on the tilt $\eta$ alone and does not vanish, so
Eq.~\eqref{eq:H0H2} determines $H_2$ algebraically in terms of $H_0$ and
$\eta$.

Third, the soliton response is determined by the action.  Linearising
the Skyrme field equation about the hedgehog yields two coupled second-order
equations for $(\delta F,\eta)$, sourced by the metric perturbation.  Eliminating $H_2$ through Eq.~\eqref{eq:H0H2} and $K$ through the
remaining constraint leaves  a coupled system
\begin{equation}
\mathcal T\big[H_0,\ \delta F,\ \eta\big]=0
\label{eq:l2system}
\end{equation}
of three second-order equations. 
The stress-energy and Einstein components entering $\mathcal T$, and the
checks they satisfy, are collected in Appendix~\ref{app:tidal}.

\subsection{Boundary conditions and extraction of \texorpdfstring{$k_2$}{k2}}\label{sec:l2bc}

Each of $H_0$, $\delta F$ and $W$ obeys a second-order equation, so there are six integration constants. Each function has a regular and a singular branch, and regularity removes three of the six integration constants. The overall normalisation of a linear problem is free, which leaves two physical shooting parameters.

At leading order the two sectors decouple. Up to Skyrme-sourced corrections that are subleading near a
regular centre, $H_0$ obeys the same equation as in the perfect-fluid case. Its indicial exponents are $\{+2,-3\}$ and the regular branch is
$H_0\to c_{H_0}x^2$. 

The soliton perturbation $(\delta F,W)$, linearised
about the central value $F\to\pi$, obeys a coupled pair of Euler-type
equations with four indicial exponents,
$n\in\{+1,+3,-2,-4\}$, now paired as $\delta F\sim x^n$, $W\sim B(n)x^{n-1}$.  The two regular
branches give $\delta F\to a_1x+a_3x^3$ and
$W\to a_1B(1)+a_3B(3)x^2$
with
\begin{equation}
B(1)=-\frac{\pi}{2b},\qquad B(3)=\frac{\pi(7b^2+2)}{6b},
\label{eq:centerB}
\end{equation}
Once $c_{H_0}=1$ fixes the normalisation, $(a_1,a_3)$ are the
two physical shooting parameters. These central branches enforce smooth Cartesian
components of the perturbed chiral field at the origin.

At large $x$ the metric function separates into the imposed tidal field and
the induced response,
\begin{equation}
H_0\;\longrightarrow\;c_1x^2+c_2x^{-3},
\label{eq:Hasym}
\end{equation}
where the convention $Q_{ij}=-\lambda\mathcal E_{ij}$ gives
\begin{equation}
 k_2=\frac{1}{2x_R^5}\frac{c_2}{c_1},\qquad
 \Lambda=\frac{1}{3\mu^5}\frac{c_2}{c_1},\qquad
 \mu\equiv\frac{GM}{L_0}=\alpha\bar m .
 \label{eq:k2farfield}
\end{equation}
To fix the sign independently of the asymptotic weak-field identification,
write the exact Schwarzschild exterior as
$H_0=a_P\widehat P_{22}(z)+a_Q\widehat Q_{22}(z)$, with
$z=x/\mu-1$, and $\widehat P_{22}\sim z^2$ and $\widehat Q_{22}\sim z^{-3}$ are the normalised associated
Legendre solutions.
In the identical $H_0$ sign convention, the
exact exterior matching relation is $2k_2=(a_Q/a_P)(\mu/x_R)^5$ \cite{damour/2009}.  Our normalized modes are
$x^2-2\mu x=\mu^2\widehat P_{22}$ and
$5Q_2^2(z)/(8\mu^3)=\mu^{-3}\widehat Q_{22}$, with $Q_2^2$ the associated
Legendre function of the second kind, so that
$a_Q/a_P=(c_2/c_1)/\mu^5$, which yields Eq.~\eqref{eq:k2farfield} with a
positive sign. A positive deformability therefore has $c_2/c_1>0$.  As an
independent weak-field check, $H_0=c_1x^2+c_2x^{-3}$ gives
$k_2=\tfrac12(2-y)/(3+y)$, where $y=x_RH_0'(x_R)/H_0(x_R)$; the
incompressible-fluid surface jump gives $y=-1$ and hence the standard
$k_2=3/4$.

The soliton perturbations carry no
externally imposed part, but their exterior falloff is not that of a single
massless $\ell=2$ scalar. In the tail  $\bm\pi=P\hat r+W\hat\theta$
is a Cartesian object, whose components mix the vector-harmonic content of
$\ell=1$ and $\ell=3$, and $(\delta F,W)$ obey a \emph{coupled} pair of
Euler-type equations as $F\to0$. Linearising  the self-sector
field equations about the tail $F\simeq C/x^2$ gives four indicial exponents,
$n\in\{+1,+3,-2,-4\}$. They pair into the standard massless-multipole
falloffs $\{\ell,-(\ell+1)\}$ for $\ell=1$ and $\ell=3$. The physical
solutions are the two decaying branches $n=-2,-4$. Requiring $\delta F$ and
$W$ to be free of their two growing modes $n=+1,+3$ supplies exactly the two
outer conditions needed to fix  the shooting parameters $(a_1,a_3)$. The tail and
central indicial sets coincide, although the powers carried by $W$ differ
between the two limits. The tidal problem here is therefore a two-parameter boundary value problem.

\section{Numerical method}\label{sec:numerics}

We first solve the background problem, which consists of determining the static, spherically symmetric equilibrium configurations of the coupled Einstein--Skyrme--fluid system, specified by the metric functions, the chiral-angle profile, and the fluid pressure and energy density.  This is a two-point boundary value problem. The Skyrme profile must
satisfy $F(0)=\pi$ and decay onto the algebraic tail \eqref{eq:tail} as $x\to \infty$, while the
fluid pressure must vanish at a finite radius, $\tilde p(x_R)=0$.  We solve this problem using a one-sided shooting method. We integrate
Eqs.~\eqref{eq:meq}--\eqref{eq:TOV} outward from $x=10^{-6}$, where the initial conditions are obtained from the regular central expansions \eqref{eq:series}--\eqref{eq:f3}. The shooting parameter is the central slope $b$ of the chiral-angle profile.

For a trial value of $b$, the solution is integrated outward from the centre to a matching radius $x_{\rm m}$, where we evaluate the amplitude of the asymptotically growing mode, $g=(xF'+2F)/3$ (see Eq.~\eqref{eq:dFSinfinity}). This combination vanishes on the decaying branch $F\propto x^{-2}$, so the physical solution is the root of $g(b)=0$. We find the root by bracketing and bisection successively at $x_{\rm m}=10,20,40,80,160,320,400$, using the root found at one radius to centre the bracket at the next. This shooting problem is intrinsically ill-conditioned.  The asymptotic solutions of Eq.~\eqref{eq:dFSinfinity} are $F\propto x$ and $F\propto x^{-2}$. Thus, an error in the shooting parameter generates a growing component whose magnitude relative to the physical tail increases as $x^3$. Increasing $x_{\rm m}$ therefore tightens the determination of $b$, and we tighten the tolerance on $b$ as $x_{\rm m}^{-3}$. 

After determining the final shooting parameter, we integrate the solution to $x=400$, which serves as a finite numerical approximation to the asymptotic boundary. We use a ninth-order explicit Runge--Kutta scheme with relative tolerance $10^{-12}$. To verify that the mass function has reached its asymptotic regime, we compare its values at $x_1=2\max(x_R,10)$, restricted to $30\le x_1\le140$, and at $x_2=1.3x_1$, and require a relative difference smaller than $5\times10^{-3}$. The stellar mass is read at $x_1$. This is an acceptance criterion, not a mass uncertainty. 

Explicitly, the outward integration advances the state
$\bm y=(m,\ln A,F,G,\tilde p,m_{\rm Sk})$, where $G\equiv F'$ and
$m_{\rm Sk}'=x^2\tilde\varepsilon_{\rm Sk}$ accumulates the gravitating
soliton mass inside radius $x$. 
Eqs.~\eqref{eq:meq}--\eqref{eq:TOV} become
\begin{align}
m'&=x^2\left(\tilde\varepsilon_{\rm Sk}+\tilde\varepsilon\right) ,\nonumber\\
(\ln A)'&=\alpha x\left[\left(1+2s\right)G^2
+\frac{\tilde\varepsilon+\tilde p}{N}\right],\nonumber\\
G'&=\frac{\sin 2F\,(1+u+s)}{QN}-G\left[\frac{Q'}{Q}+\frac{N'}{N}+(\ln A)'\right],\nonumber\\
\tilde p'&=-\frac{\alpha(\tilde\varepsilon+\tilde p)\left[m+x^3(\tilde p+\tilde p_r)\right]}{x^2N},
\label{eq:firstorder}
\end{align}
with $Q\equiv x^2+2\sin^2\!F$. 
The fluid is closed by the EOS
\eqref{eq:pwp_dimless} inverted in $\tilde p$, so that on each polytropic piece
\begin{equation}
\tilde\varepsilon'=\frac{\tilde\varepsilon+\tilde p}{\Gamma_i\tilde p}\,\tilde p',
\qquad
(\ln\tilde\rho)'=\frac{\tilde p'}{\Gamma_i\tilde p},
\label{eq:closure}
\end{equation}
where $\Gamma_i$ coincides with the adiabatic index $\Gamma_{\rm ad}$ of
Sec.~\ref{sec:linear} and $c_s^2=\Gamma_i\tilde p/(\tilde\varepsilon+\tilde p)$. The second relation supplies
$n_0\propto\tilde\rho$ in Eq.~\eqref{eq:Nb}. The fluid terms are switched off
once $\tilde p$ falls below the pressure at $\rho=10^{6}\,\mathrm{g\,cm^{-3}}$,
which defines the surface $x_R$, and the integration continues through the
Einstein--Skyrme exterior to $x=400$.

With the fluid removed, the flat-space limit $\alpha\to0$ gives the classical
$B_D=1$ soliton mass
\begin{equation*}
M=4\pi\bar m\,\frac{f_D}{e_D}
\simeq72.92\,\frac{f_D}{e_D},\qquad \bar m\simeq5.803.
\end{equation*}
\citet{Adkins1983} obtain $M\simeq36.5F_\pi/e$.
Matching the quadratic and quartic terms of their Lagrangian to
Eq.~\eqref{eq:LSk} gives $F_\pi=2f_D$ and $e=e_D$ in natural units, so the
two masses agree to their quoted precision. This is the classical soliton
mass without a pion-mass term or a collective-rotation correction.

Sequences at fixed $\alpha$ and dimensionless EOS are generated by continuation in $\tilde\rho_c$, using the converged value of $b$ from each configuration as the initial guess for the next. This significantly reduces the bracketing search, typically requiring only a few evaluations per configuration.

We then determine the radial stability of these equilibrium configurations
by solving the eigenvalue problem \eqref{eq:evp} with a shooting method. We integrate the background together with two independent solutions with $(\xi,\delta F)\simeq(x,0)$ and $(0,x)$ at the centre. As fluid variables we use the displacement $\xi$ and the Lagrangian pressure perturbation $\Delta\tilde p$. This choice is important because at the dividing densities of the EOS the adiabatic index is discontinuous, which makes $\xi'$ jump while $\xi$ and $\Delta\tilde p$ remain continuous. Integrating $(\xi,\xi')$ therefore misplaces the marginal point of the purely baryonic sequence. At the fluid surface, we record $\Delta\tilde p$ and set the background fluid pressure to zero, ensuring that the integration crosses the surface only once. Beyond the surface, we continue integrating only the soliton perturbation $\delta F$ through the exterior tail up to the matching radius $x_{\rm m}$.

The exterior soliton perturbation has growing and decaying branches, and we remove the growing one at $x_{\rm m}$. For $\omega=0$, the asymptotic solutions are $\delta F\sim x$ and $\delta F\sim x^{-2}$. The combination $g=(x\,\delta F'+2\,\delta F)/3$ vanishes on the decaying branch, so we impose $g=0$ at $x_{\rm m}=\max(40,\,1.1\,x_R)$. For $\omega^2<0$, the solutions of the asymptotic equation~\eqref{eq:dFinfinity} are exponentially growing or decaying, and we select the decaying one by imposing $g=\delta F'+[\kappa+x^{-1}+\{x(\kappa x+1)\}^{-1}]\delta F=0$ at $x_{\rm m}=\max(40,\,1.1\,x_R,\,8/\kappa)$.
 
 A physical mode is a combination of the two regular solutions that satisfies both $\Delta\tilde p=0$ at the surface and the outer condition $g=0$ at the matching radius. Writing $\Delta\tilde p_i$ and $g_i$ for the values obtained from solution $i=1,2$, such a combination exists only when the determinant
\begin{equation}
D=\Delta\tilde p_1\,g_2-\Delta\tilde p_2\,g_1
\end{equation}
vanishes.

Finally, we compute the tidal response. Both background and tidal shooting are ill-conditioned.
Since the growing and decaying exponents of
$(\delta F,W)$ span $n=+3$ down to $n=-4$, an error in either shooting
parameter grows as $x^7$ relative to the physical tail, against $x^3$ for the
background problem, where linearisation of Eq.~\eqref{eq:Feq} about $F=0$ gives growing and decaying powers $x$ and $x^{-2}$. Because the endpoint residual is affine in the two centre amplitudes, we determine them by integrating three solutions and cancelling the two growing modes $\{x,x^3\}$ at the matching radius with a $2\times2$ linear solve. The $x^7$ amplification limits the accuracy of this cancellation at large $x_{\rm m}$.

A further consequence of the algebraic tail is that the exterior is not
vacuum, so Eq.~\eqref{eq:Hasym} holds only asymptotically. We first remove
the finite-mass vacuum corrections by projecting $(H_0,H_0')$ on the exact
static Schwarzschild modes, normalised as
\begin{align}
 H_{\rm grow}&=x^2-2\mu x,\nonumber\\
 H_{\rm dec}&=\frac{5}{8\mu^3}Q_2^2(x/\mu-1)
             =x^{-3}+3\mu x^{-4}+O(x^{-5}).
\end{align}

Substituting the background tail expansion \eqref{eq:tail}  and
$H_0=c_1x^2+P_2x^{-2}+\cdots$ into the full $tt$ Einstein equation gives
\begin{equation}
 \delta G^t{}_t-2\alpha\delta T^t{}_t
 =4\left(P_2-\alpha c_1C^2\right)x^{-4}+O(x^{-5}),
\end{equation}
and hence the leading particular solution is fixed analytically:
\begin{equation}
 H_0^{\rm part}=\alpha c_1C^2x^{-2},\qquad P_2=\alpha c_1C^2.
 \label{eq:P2tail}
\end{equation}
If the vacuum projection at radius $x$ returns $c_2^{\rm eff}(x)$, direct
substitution in the two power-law projectors therefore gives
\begin{align}
 c_2^{\rm eff}(x)&=c_2+\frac45\alpha c_1C^2x+O(x^{-1}),\nonumber\\
 c_1^{\rm eff}(x)&=c_1+\frac{P_2}{5x^4}+O(x^{-5}).
 \label{eq:tailresponsefit}
\end{align}
We subtract the analytic term using the local estimator $C(x)=x^2F(x)$ and
fit the corrected response in $\{1,x^{-1},x^{-2}\}$. Varying the fitting
window quantifies the remaining tail truncation and floating-point
cancellation. Matching at arbitrarily large radius is counterproductive
because the desired $x^{-3}$ term becomes progressively smaller relative to
the imposed $x^2$ field.

\section{Results}\label{sec:results}

\subsection{Soliton profiles and the anisotropy profile}\label{sec:profiles}

\begin{figure}
    \centering
    \includegraphics[width=\linewidth]{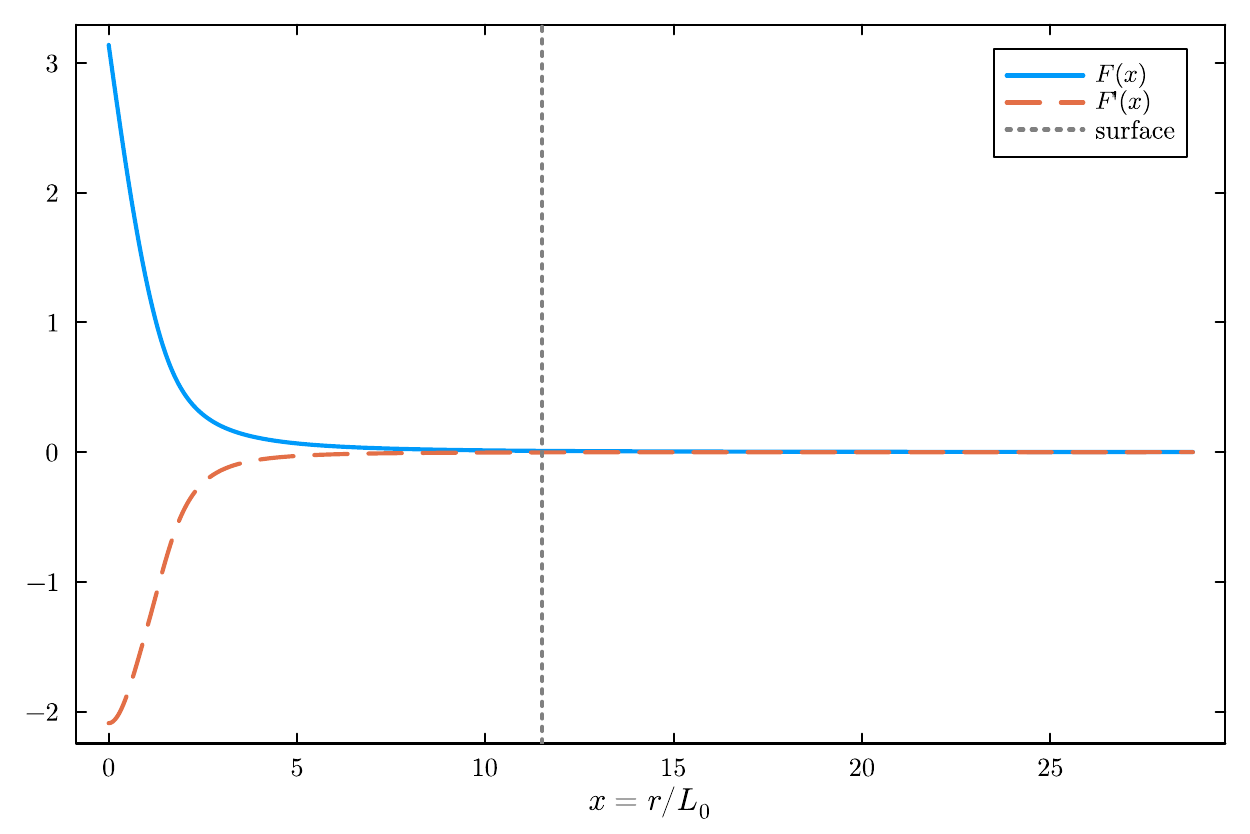}
    \caption{Skyrme profile function $F(x)$ and its derivative $F'(x)$ for the
    reference configuration (SLy EOS, $\alpha=10^{-2}$, $L_0=1\,\mathrm{km}$,
    $\rho_c=10^{15}\,\mathrm{g\,cm^{-3}}$). The dotted line marks the fluid
    surface.}
    \label{fig:skyrme}
\end{figure}

\begin{figure}
    \centering
    \includegraphics[width=\linewidth]{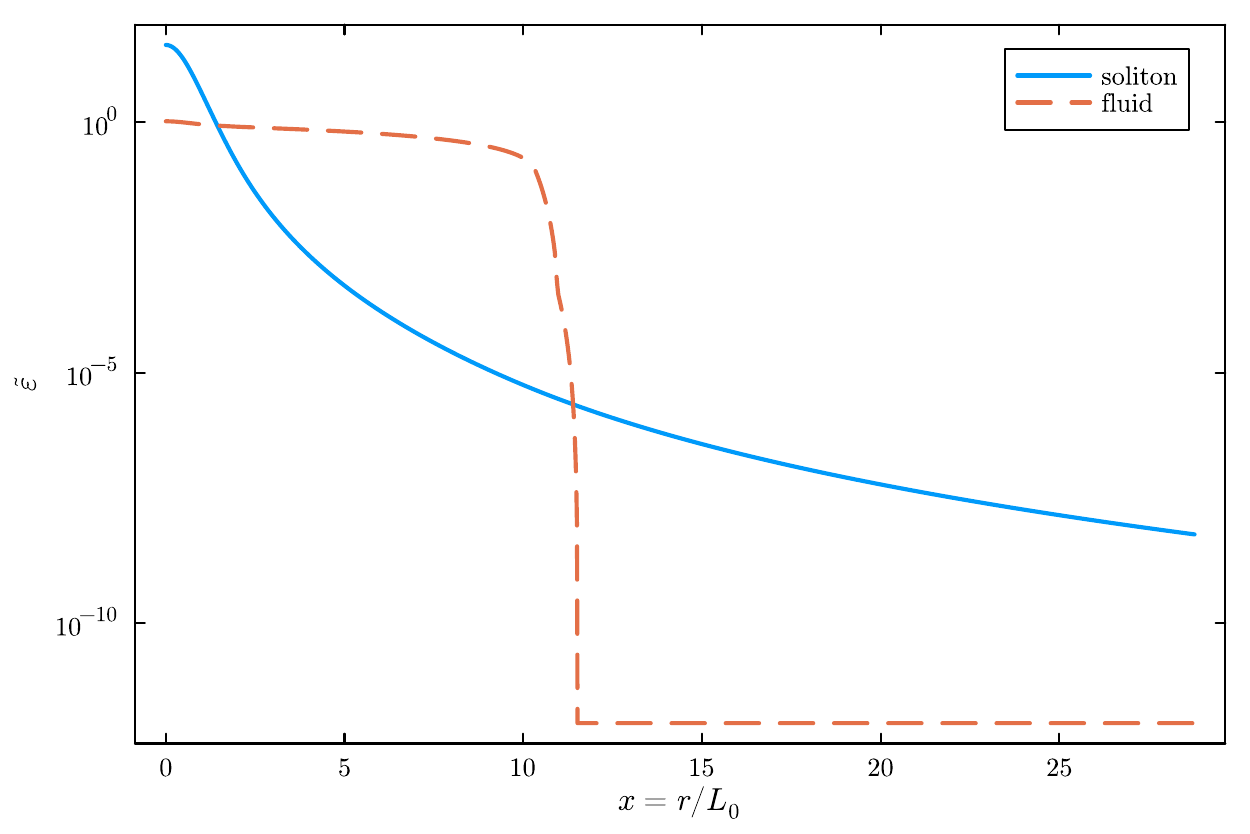}
    \caption{Energy densities of the soliton (solid) and of the fluid (dashed)
    for the configuration of Fig.~\ref{fig:skyrme}, in the units of
    Eq.~\eqref{eq:units}. The soliton dominates the centre and extends beyond
    the fluid surface with its algebraic tail.}
    \label{fig:spike}
\end{figure}

\begin{figure*}
    \centering
    \includegraphics[width=0.8\linewidth]{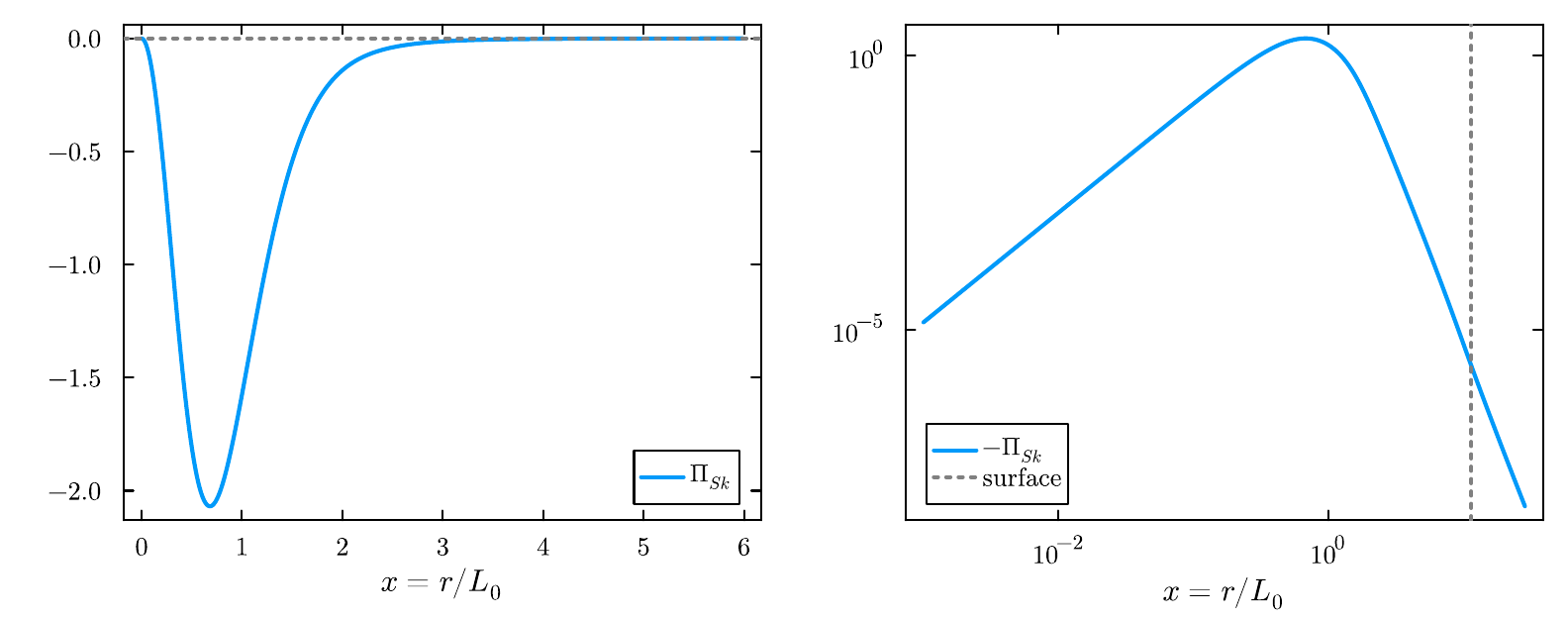}
    \caption{Anisotropy $\Pi_{\rm Sk}=\tilde p_\perp-\tilde p_r$ of the soliton for
    the configuration of Fig.~\ref{fig:skyrme}. Left: linear scale near the
    core. Right: $-\Pi_{\rm Sk}$ on logarithmic axes, showing the $x^2$ growth at
    the centre and the $x^{-6}$ tail; the dotted line marks the fluid surface.
    $\Pi_{\rm Sk}<0$ at all radii.}
    \label{fig:anisotropy}
\end{figure*}

Figures~\ref{fig:skyrme}--\ref{fig:anisotropy} show a representative
configuration: the SLy EOS with $\alpha=10^{-2}$,
$L_0=1\,\mathrm{km}$, and central pressure $\tilde p_c=0.198$ ($\rho_c=10^{15}\,\mathrm{g\,cm^{-3}}$, i.e.\ $\tilde\rho_c=\rho_c/\rho_0=0.933$ with $\rho_0=1.072\times10^{15}\,\mathrm{g\,cm^{-3}}$), which has
$M=1.112\,\Msun$  and $R=11.51\,\mathrm{km}$ ($x_R=11.51$). The profile starts at the centre with
slope $b=2.089$, slightly steeper than the flat-space value $2.0075$, and has
dropped to $F=0.0098$ at the fluid surface. The soliton carries a
gravitating mass of $0.0378\,\Msun$ inside the star, $4\%$ below the
flat-space value $M_{\rm Sk}=0.0393\,\Msun$ of Eq.~\eqref{eq:MSk}. Its energy
density is sharply peaked: at the center it is $33$ times the fluid energy density, and it falls below the fluid value at $x=1.44$. The
topological soliton is therefore compact on the scale of the star. Beyond the fluid surface the
soliton continues with the tail~\eqref{eq:Finfinity}.

The anisotropy, shown in Fig.~\ref{fig:anisotropy}, is negative at every radius.  It grows as $x^2$ near the center, reaches its minimum $\Pi_{\rm Sk}=-2.07$ at $x=0.68$, and decays as $x^{-6}$ in the tail. It is thus effectively confined to $x\lesssim3$, well inside the baryonic star.
 The same single
negative well, with an extremum between $-2.0$ and $-2.9$, is found in all
configurations we have computed: the flat-space soliton and stars built on
SLy and MPA1 across $\alpha=10^{-3}$--$3\times10^{-2}$ and
$L_0=0.4$--$2.5\,\mathrm{km}$. In all of them, the radial over-pressure found at the center and in the tail from the boundary expansions persists at intermediate radii.

\subsection{Stellar sequences}\label{sec:sequences}

\begin{figure*}
    \centering
    \includegraphics[width=\linewidth]{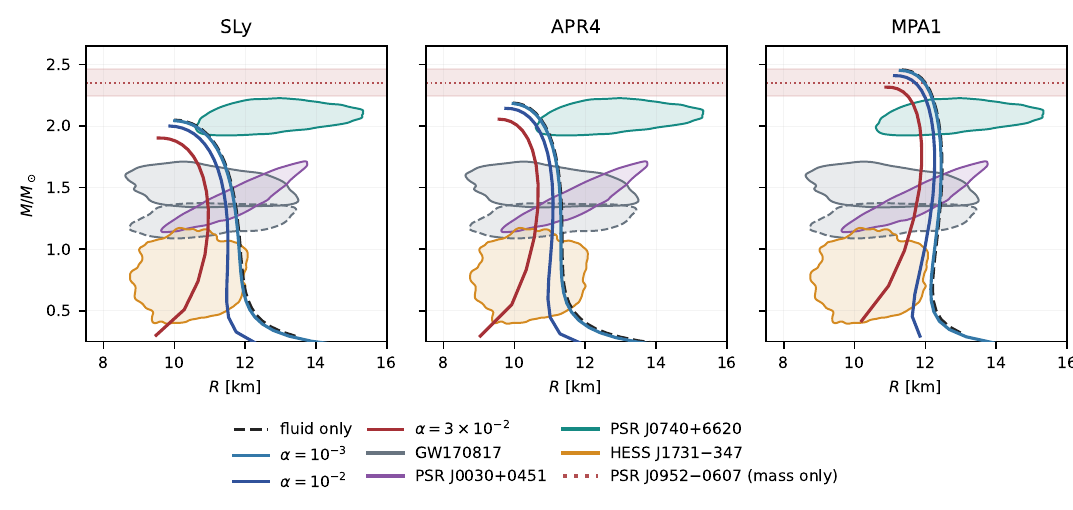}
    \caption{Mass--radius sequences of the anchor equations of state at
    $L_0=1\,\mathrm{km}$, without a soliton (dashed) and for three values of the
    coupling, up to the maximum mass. Configurations below $0.2\,\Msun$ are
    omitted. Shaded regions enclose $90\%$ of the two-dimensional kernel-density
    estimates of the published mass--radius posteriors: PSR J0030+0451
    (ST+PDT, NICER--XMM) \cite{vinciguerra/2024}, PSR J0740+6620
    (NICER--XMM) \cite{salmi/2024}, HESS J1731$-$347 (X-ray-only carbon
    atmosphere, with the Gaia parallax prior) \cite{doroshenko/2022}, and
    the two GW170817 components (heavier: solid boundary; lighter: dashed
    boundary) from the equation-of-state-insensitive radius analysis
    \cite{abbott/2018radii}. The GW radius regions assume the general-relativistic
    relations used in that analysis and serve only as a visual comparison.
    The horizontal band and dotted central line mark the $1\sigma$ mass
    estimate $M=2.35\pm0.11\,\Msun$ for rapidly rotating  PSR J0952$-$0607
    \cite{romani/2026}; no radius constraint is implied. The comparison with our nonrotating sequences is only illustrative.}
    \label{fig:MR}
\end{figure*}

Figure~\ref{fig:MR} shows the mass--radius sequences of the three EOS anchors at
$L_0=1\,\mathrm{km}$ and $\alpha=10^{-3}$, $10^{-2}$, and $3\times10^{-2}$,
corresponding to $M_{\rm Sk}=0.0039$, $0.039$, and $0.118\,\Msun$, respectively, together
with the purely baryonic sequence.   The shaded regions  place these sequences beside published
mass--radius posteriors, including analyses with the Neutron Star Interior
Composition Explorer (NICER) and XMM-Newton. We denote the radius at $1.4\,\Msun$ by
$R_{1.4}$.

The admixed Skyrmion lowers the maximum mass and
contracts the star at fixed mass. For the SLy anchor, $R_{1.4}$  decreases
from $11.70\,\mathrm{km}$ without a soliton to $11.43$ and $10.93\,\mathrm{km}$
at $\alpha=10^{-2}$ and $3\times10^{-2}$, respectively.  The corresponding
changes are comparable for the APR4 anchor 
($11.32\to11.09\to10.66\,\mathrm{km}$) and the MPA1 anchor
($12.43\to12.20\to11.77\,\mathrm{km}$). The weak-coupling limit
is recovered smoothly: at $\alpha=10^{-3}$ the maximum mass differs from the
baryonic value by about $0.2\%$ and $R_{1.4}$ by at most $0.03\,\mathrm{km}$. At fixed mass the radius %and tidal deformability 
approaches the purely
baryonic values linearly in $M_{\rm Sk}$. When the soliton
is removed, $M$ and $R$ are independent of $(\alpha,L_0)$ for a given
EOS, as required by the unit conversion in Sec.~\ref{sec:units}; our
numerical results satisfy this consistency check to within
$3\times10^{-12}$ in $M$ and $3\times10^{-4}$ in $R$.

The existence of the gravitating Skyrmion  imposes an additional
restriction on the parameter space.
The lower branch of static, gravitating $B=1$ Skyrmion solutions terminates near a critical coupling \cite{Bizon1992}. Our shooting method finds the regular
vacuum solution up to $\alpha=0.0400$, with the central slope $b$ rising steeply
towards a fold, and finds no solution from $\alpha=0.0405$ onwards. Here a fold is a
turning point of the solution branch as the coupling $\alpha$ is varied.
Its location translates into a reference exclusion on the soliton mass,
\begin{equation}
M_{\rm Sk}\gtrsim M_{\rm fold}(L_0)
\equiv0.159\,\Msun\left(\frac{L_0}{\mathrm{km}}\right).
\label{eq:existence}
\end{equation}
This bound follows from the numerically determined endpoint of the vacuum branch and is independent of observational data. In the tested sequences, the admixed fluid shifts the fold to lower $\alpha$ only at central densities near the maximum-mass configuration. Applying the vacuum bound as a universal exclusion for fluid-admixed stars is therefore an assumption; moreover, the failure of the shooting method does not establish that other solution branches do not exist.

To quantify the effect of the topological soliton on the maximum mass, we define the shift $\Delta M_{\rm max}\equiv M_{\rm max}-M_{\rm max}^{\rm bar}$, the difference between the maximum mass of a sequence with a soliton and that of the purely baryonic sequence with the same EOS. We computed the sequences of the
three EOS anchors on the grid $\alpha\in\{1,2,5,10,20,30\}\times10^{-3}$ and
$L_0\in\{0.5,1,2,3\}\,\mathrm{km}$, giving $72$ configurations. Of these, $71$ reach a
turning point. The remaining one, with the SLy anchor,  $\alpha=3\times10^{-2}$ and 
$L_0=3\,\mathrm{km}$ ($M_{\rm Sk}=0.35\,\Msun$), terminates at the soliton fold
at $M=1.32\,\Msun$ before turning. Thus, satisfying the
vacuum-branch existence criterion does not guarantee that a
fluid-admixed sequence reaches a mass extremum.

\begin{figure}
    \centering
    \includegraphics[width=\linewidth]{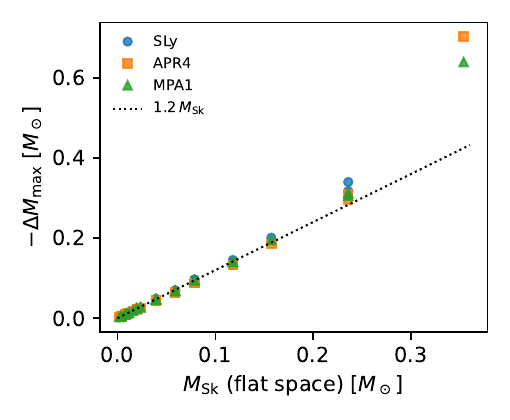}
    \caption{Shift of the maximum mass against the flat-space soliton mass for
    the $71$ configurations of the $(\alpha,L_0)$ grid that reach a turning
    point. The dotted reference line is $-\Delta M_{\rm max}=1.2\,M_{\rm Sk}$.}
    \label{fig:dMmax}
\end{figure}

Figure~\ref{fig:dMmax} shows $\Delta M_{\rm max}$ against
$M_{\rm Sk}$. For $M_{\rm Sk}<0.1\,\Msun$ the shift is linear and nearly
universal, $-\Delta M_{\rm max}/M_{\rm Sk}=1.06$--$1.24$ across the three anchors and $0.5\le L_0\le3\,\mathrm{km}$. At $L_0=1\,\mathrm{km}$ it is $1.13$ (APR4), $1.20$--$1.21$ (MPA1) and $1.23$ (SLy). At fixed EOS it decreases with $L_0$ by about $10\%$ between $0.5$ and $3\,\mathrm{km}$. For larger solitons it steepens, and this ratio reaches $1.4$ (SLy) to
$2.0$ (APR4). 
Thus, the decrease in the
maximum stellar mass exceeds the soliton mass itself, consistent with the
steepening of the central pressure gradient in the central expansion
\eqref{eq:series}. The gravitating soliton mass inside the star remains
between $88\%$ and $99\%$ of its flat-space value \eqref{eq:MSk}, while
its contribution ranges from $0.08\%$ to $21\%$ of the maximum stellar
mass across the parameter grid.

\subsection{Stability}\label{sec:stability}

We test the turning-point criterion using SLy sequences at
$L_0=1\,\mathrm{km}$, both without a Skyrmion and with
$\alpha=10^{-2}$ and $3\times10^{-2}$. For each sequence, we evaluate the zero-frequency determinant $D$
across the maximum-mass configuration. In all three cases $D$ changes sign
exactly once, and its zero coincides with the maximum of $M(\tilde\rho_c)$.  
The zero of $D$, the maximum of $M$, and the extremum of the baryon number
$N_{\rm b}$ agree to within $5\times10^{-8}$ in
$\tilde\rho_c/\tilde\rho_{c,\max}$. This is the precision to which polynomial fits
locate the maximum with fixed start radius, integration tolerances and
outer matching. This agreement is not a total uncertainty estimate; joint
refinement of those choices remains necessary. 

Two additional checks support the numerical result. First, the first law $\dd M/\dd N_{\rm b}=\mu_\infty$ holds to $5\times10^{-8}$ along the sequences. Second, away from the maximum $D$ is of order unity, indicating that its zero is localized
rather than part of a broadly degenerate region. Moreover, the marginal mode mixes the two components: near the centre the ratio of the soliton perturbation to the fluid displacement, $\delta F/\xi$, is $0.56$ for $\alpha=10^{-2}$ and $1.35$ for $\alpha=3\times10^{-2}$. Both fields vanish linearly at $x=0$, so the ratio does not depend on the normalisation of the mode.

The zero-frequency result does not, by itself, establish the absence
of other unstable modes on the lower-mass branch. To investigate this
possibility, we searched for  sign-changes of $D(\omega^2)$ on a 24-point logarithmic
grid in $\omega^2\in[-10^{-2},-10^{-9}]$. For the SLy EOS at $L_0=1\,\mathrm{km}$, with no soliton and with solitons of $\alpha=10^{-2}$ and $3\times10^{-2}$, we find no sign change at $\tilde\rho_c/\tilde\rho_{c,\max}=0.5$, $0.8$, $0.9$, $0.95$ and $0.99$, whereas the same search finds a negative mode at $1.02$ in all three cases. This finite search can identify
negative eigenvalues within the sampled range but cannot establish
their absence or provide a complete mode count. 

Above the maximum, we compute negative modes at
$\tilde\rho_c/\tilde\rho_{c,\max}=1.02$, $1.05$, and $1.10$ using the
lapse-consistent outer condition. Table~\ref{tab:radialgrowth} reports their
growth times measured at infinity,
$\tau=L_0/(c\sqrt{-\omega^2/A_\infty^2})$. At equal fractional distance
above each sequence's maximum, the solitons increase the growth rate by
$4$--$10\%$.

These modes are bracketed on $24$ logarithmically spaced values of
$\omega^2\in[-10^{-1},-10^{-6}]$ (before lapse normalization) with a
relative frequency-root tolerance of $10^{-8}$.
Increasing $x_{\rm m}$ from $40$ to $320$ changes the squared frequencies
by less than $6\times10^{-7}$ fractionally. At $\tilde\rho_c/\tilde\rho_{c,\max}=1.05$, reducing the starting radius from $2\times10^{-3}$ to
$2.5\times10^{-4}$ and tightening the relative tolerance from $10^{-10}$
to $2.5\times10^{-11}$ changes the squared frequencies by less than $3\times10^{-8}$.
These checks concern the tabulated negative modes; they do not calibrate the uncertainty of the zero-mode location. 

\begin{table}[tb]
\caption{Radial growth times at infinity in microseconds for SLy sequences
at $L_0=1\,\mathrm{km}$, evaluated with $x_{\rm m}=320$.
The central density is normalized by each sequence's own maximum-mass density.}
\label{tab:radialgrowth}
\begin{ruledtabular}
\begin{tabular}{cccc}
$\tilde\rho_c/\tilde\rho_{c,\max}$ & No soliton & $\alpha=0.01$ & $\alpha=0.03$ \\
\hline
1.02 & 305.026 & 290.831 & 277.140 \\
1.05 & 194.048 & 185.272 & 177.315 \\
1.10 & 138.531 & 132.547 & 127.741 \\
\end{tabular}
\end{ruledtabular}
\end{table}

\subsection{Tidal deformability}\label{sec:tidalresults}

We tested the exterior extraction on five representative configurations from
the SLy, APR4, and MPA1 EOS at $\alpha=10^{-2}$ and $L_0=1$~km.
The sample spans $0.59\leq M/M_\odot\leq1.98$. Varying the matching radius
over $25\leq x_{\rm m}\leq100$ changes $k_2$ by at most
$4.5\times10^{-9}$ fractionally. Across three overlapping radial fit windows
the maximum fractional spread is $1.1\times10^{-6}$, while changing the
inverse-tail truncation from the production order two to orders one and three
changes $k_2$ by at most $4.2\times10^{-6}$. The largest shooting residual
and response-matrix condition number are $8.6\times10^{-9}$ and
$1.33\times10^5$, respectively. Thus Float64 arithmetic and the unscaled
basis are adequate over the tested domain. Production uses
$x_{\rm m}=\min[\max(2x_R,25),100]$ with fit windows extending to
$x\le\min(50,0.8\,x_{\rm m})$; a separate test on eight configurations with
$19\lesssim x_R\lesssim42$, the regime of small $L_0$, gives a maximum window
spread of $7.5\times10^{-8}$, inverse-tail order spread of
$9.5\times10^{-7}$, shooting residual of $3.8\times10^{-9}$, and condition
number of $1.1\times10^5$, all within the bounds above. Matching beyond
$x_{\rm m}=100$ is not certified.

\begin{figure*}
    \centering
    \includegraphics[width=\linewidth]{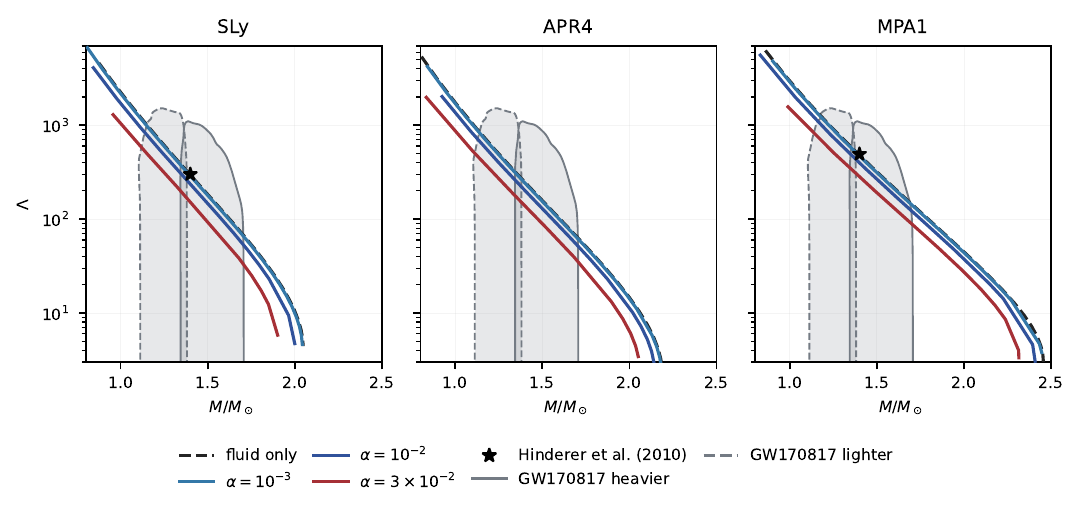}
    \caption{Tidal deformability against mass for the anchor equations of
    state at $L_0=1\,\mathrm{km}$, without a soliton (dashed) and for three values
    of the coupling. Stars mark the values at $1.4\,\Msun$ of
    Ref.~\cite{hinderer/2010} for the tabulated SLy and MPA1 equations of
    state. Gray regions enclose $90\%$ of the separate $(M,\Lambda)$ posterior
    marginals for the heavier (solid boundary) and lighter (dashed boundary)
    GW170817 components from the low-spin PhenomPNRT analysis
    \cite{abbott/2019}, with detector-frame masses divided by $1+z$ for
    $z=0.0099$. These projections show the data scale; the inference uses the
    joint posterior in the mass ratio and both component deformabilities,
    retaining their correlations.}
    \label{fig:LambdaM}
\end{figure*}

Figure~\ref{fig:LambdaM} shows $\Lambda(M)$ for the three EOS anchors at
$L_0=1\,\mathrm{km}$ and the couplings of Fig.~\ref{fig:MR}. We denote the
deformability at $M=1.4\,\Msun$ by $\Lambda_{1.4}$.

In the weak-coupling
limit the sequences reproduce the perfect-fluid results.  For the purely baryonic
stars we find $\Lambda_{1.4}=295$, $k_2=0.0762$ (SLy) and
$\Lambda_{1.4}=480$, $k_2=0.0914$ (MPA1). Ref.~\cite{hinderer/2010} reports
$k_2=0.0763$ and $0.0924$ for the tabulated EOSs, equivalently
$\Lambda_{1.4}\simeq300$ and $492$. 
The $1.5$--$2.5\%$ differences in $\Lambda$ are those expected from the
$0.3\%$ radius residual of the piecewise-polytropic fits, amplified by
$\Lambda\propto R^5$. At $\alpha=10^{-3}$ the topological soliton lowers $\Lambda_{1.4}$
by a further $2\%$.

A topological soliton reduces the tidal deformability substantially. At
$M_{\rm Sk}=0.039\,\Msun$ ($\alpha=10^{-2}$) and $0.118\,\Msun$
($\alpha=3\times10^{-2}$), $\Lambda_{1.4}$ falls from $295$ to $236$ and $152$
for SLy, from $248$ to $202$ and $139$ for APR4, and from $480$ to $398$ and
$283$ for MPA1. At fixed mass,
$\ln\Lambda=\ln k_2+5\ln R+\mathrm{const}$, and the two terms contribute
comparably: for SLy at $\alpha=10^{-2}$, $\Delta\ln k_2=-0.109$ and
$5\,\Delta\ln R=-0.116$. About half of the reduction is represented by the
change in the Love number rather than the explicit $R^5$ factor.

As an off-shell sensitivity diagnostic, we
recompute $k_2$ on the same star with two frozen-soliton variants, one holding
$\delta F=W=0$ while keeping the metric-induced $\delta T^{\rm Sk}_{\mu\nu}$,
and one removing $\delta T^{\rm Sk}_{\mu\nu}$ altogether. Neither solves the
full field equations, but at $M=1.4\,\Msun$ both change $\ln k_2$ by less than
$0.2\%$ of $\Delta\ln k_2$ at $L_0=1\,\mathrm{km}$ and $2\%$ at
$2\,\mathrm{km}$; at $3\,\mathrm{km}$ the change is $1$--$10\%$, and depends on the variant.
Relative residuals of the omitted $tt$ equation have medians of
$10^{-4}$--$10^{-2}$, compared with $2$--$7\times10^{-9}$ for the full
solution. These off-shell comparisons do not define a conserved decomposition
or a physical percentage attributable to the direct soliton response. Of the
$202$ configurations computed, $26$ are rejected by the background acceptance
test on the soliton tail, mostly near the maximum mass for
$\alpha\ge10^{-2}$; they are omitted from the figure.

\subsection{Observational constraints}\label{sec:obs}

We now confront the model with current astrophysical data. We ask
whether a $B=1$ Skyrmion inside neutron stars is favoured or
constrained by the NICER measurements of PSR J0740+6620 and PSR J0030+0451 and
by the tidal deformability measured in GW170817.  We infer the hidden-sector
parameters jointly with the hadronic equation of state, and compare the
hypothesis that every star hosts a topological soliton ($H_1$) with the hypothesis that none
does ($H_0$).

\subsubsection{Parameters and priors}

The
global parameters are the four core parameters of Eq.~\eqref{eq:pwpparams},
uniform in $\log_{10}p_1\in[33.9,34.9]$ and $\Gamma_{1,2,3}\in[1.0,4.5]$, together with 
the pair $(M_{\rm Sk},L_0)$, with $M_{\rm Sk}$ uniform on $[0,0.3]\,\Msun$ and
$L_0$ log-uniform on $[0.3,3]\,\mathrm{km}$. We sample $M_{\rm Sk}$ rather than
$\alpha$ because $M_{\rm Sk}\propto\alpha L_0$ %[Eq.~\eqref{eq:MSk}] 
runs along
the principal degeneracy of the native couplings, and we sample it linearly  so that the null value
$M_{\rm Sk}=0$ lies inside the support.

We denote the six global parameters by $\boldsymbol\theta$. Under the alternative hypothesis $H_1$, the $B=1$ skyrmion is present, with the same couplings in the two NICER pulsars and in both components of GW170817. Under the null hypothesis $H_0$, the hidden-sector is absent from all four stars. We do not consider population mixtures in which only some stars contain a topological soliton. 

Each observed star carries its gravitational mass as a nuisance parameter. For the two NICER pulsars, it is
uniform on $[1.0\,\Msun,M_{\rm max}(\boldsymbol\theta)]$. For GW170817, with  $M_1$ and $M_2$ the heavier and lighter source-frame component masses,  we fix the source-frame chirp mass
$\mathcal M\equiv(M_1M_2)^{3/5}/(M_1+M_2)^{1/5}$ and sample the mass ratio 
$q\equiv M_2/M_1$ uniformly in $[0.5,1]$, which determines both component masses. Indexing
stars by mass rather than by central density aligns the sequences of different
EOSs and makes the mass-support condition
$M_i\le M_{\rm max}(\boldsymbol\theta)$ explicit for each star $i$. We assume the lower
equilibrium branch is stable. The limited radial search of
Sec.~\ref{sec:stability} does not establish stability throughout inference
support or near the soliton fold.

\subsubsection{Hard constraints}\label{sec:hard}

The prior is truncated by four consistency requirements of the model, which are not measurements: (i) The EOS must be thermodynamically
consistent and have an ordered crust--core transition. (ii) The pressure must lie
within the band of Ref.~\cite{Hebeler2013} at two densities, $1.1\,n_{\rm sat}$
(the chiral effective-field-theory endpoint) and $\rho_1$ (the representative
soft/stiff continuation). 
(iii) The sound speed must satisfy $0<c_s^2\le1$ up to the
central density of the maximum-mass configuration. (iv) A static soliton
must exist.

The motivation for condition (ii) is given in Sec.~\ref{sec:eos}: $\Gamma_1$ controls the pressure between $\rho_{\rm cc}$ and $\rho_1\simeq1.9\,n_{\rm sat}$, where the parametrization of Ref.~\cite{Read2009} imposes no chiral effective-field-theory constraint. Requiring the pressure to lie within the band of Ref.~\cite{Hebeler2013} at $1.1\,n_{\rm sat}$ and at $\rho_1$ constrains $(\log_{10}p_1,\Gamma_1)$ jointly and reduces the degeneracy between $\Gamma_1$ and $M_{\rm Sk}$.

For condition (iv), we adopt the reference vacuum-branch condition of
\eqref{eq:existence}, which removes $43\%$ of the $(M_{\rm Sk},L_0)$ prior.
We emphasize that this is a model assumption rather than an observational limit. 

Close to the
fold, stellar sequences may terminate before reaching a turning point. We
exclude such configurations through a classifier trained on computed
sequences to predict whether a mass maximum is reached.  A sequence is classified as having a turning point when its maximum lies within the density grid and all configurations are present, from the first star of $0.5\,\Msun$ up to the maximum. Failures at very low central densities, where the soliton  dominates a star of $\lesssim0.2\,\Msun$, do not affect the maximum and are therefore not counted. To assess the dependence on this prescription, we repeat the inference using only the $\alpha$ cut and without the turning-point requirement.

\subsubsection{Data}

\paragraph{PSR J0740+6620.} We use the equally weighted $(M,R)$ samples from the
joint NICER and XMM-Newton analysis of Ref.~\cite{salmi/2024}. The mass prior in
that analysis was the radio-timing measurement, so the posterior density
already carries the radio mass; we do not multiply the radio likelihood a
second time.

\paragraph{PSR J0030+0451.} The inferred $(M,R)$ of this pulsar depends on the assumed
hot-spot model. We adopt the ST+PDT solution from the joint NICER and XMM-Newton
reanalysis of Ref.~\cite{vinciguerra/2024},
$M=1.40^{+0.13}_{-0.12}\,\Msun$, $R=11.71^{+0.87}_{-0.83}\,\mathrm{km}$
(68\% intervals of the released samples). We test the robustness of our results by repeating the analysis   with the
PDT-U solution from the same work and with the ST+PST result of
Ref.~\cite{riley/2019}. All three NICER analyses draw the equatorial radius
uniformly on $[3r_g(1\,\Msun),16\,\mathrm{km}]$, where $r_g(M)\equiv GM/c^2$,
independently of the mass,
and impose only hard cuts (polar radius outside the photon sphere and
$13.7\le\log_{10}g_{\rm eff}\le15.0$). For PSR J0030+0451 the mass prior is
uniform on $[1,3]\,\Msun$, so the posterior density is proportional to the
likelihood inside the region we probe.

\paragraph{GW170817.} We use the low-spin PhenomPNRT posterior samples of
Ref.~\cite{abbott/2019}, converted to the source frame using $z=0.0099$. That
analysis assumed priors uniform in the detector-frame component masses and in
$\Lambda_{1,2}\in[0,5000]$. At fixed chirp mass the former implies
$\pi(q)\propto(1+q)^{2/5}q^{-6/5}$, and we take the likelihood as the posterior
density in $(q,\Lambda_1,\Lambda_2)$ divided by $\pi(q)$, where $\Lambda_i$ is
the tidal deformability of component $i$. The binary's effective tidal
deformability is
\begin{equation}
\tilde\Lambda=\frac{16}{13}
\frac{(1+12q)\Lambda_1+(q+12)q^4\Lambda_2}{(1+q)^5}.
\label{eq:binaryLambda}
\end{equation}
Dividing by $\pi(q)$ avoids reweighting the samples to a flat prior on
$\tilde\Lambda$.

We use the NICER equatorial-radius posteriors as approximate constraints
on the static baryonic radius, although the Skyrme tail makes the exterior
nonvacuum. Rotational shape and ray-propagation corrections have not been
bounded for this model. Likewise, for GW170817 we assume the standard waveform remains
applicable after inserting the calculated static tidal deformabilities. Possible
finite-frequency soliton response and changes to spin-induced quadrupole
relations have not been bounded. The combined posterior is consequently a
conditional phenomenological constraint, rather than a model-specific
pulse-profile or binary-waveform inference. 

Each posterior density is represented by a Gaussian kernel estimate tabulated
on a regular grid. For GW170817 the samples are reflected at the boundaries
$q=1$ and $\Lambda_i=0$; the kernel covariance is taken from the unreflected
samples, since reflection would suppress the $\Lambda_1$--$\Lambda_2$
correlation that carries the measurement of $\tilde\Lambda$. To test
sensitivity to kernel smoothing, we repeat the inference with $0.7$ times
the Scott bandwidth.

\subsubsection{Emulators}\label{sec:emulators}

Each likelihood evaluation needs the maximum mass, the radius at the sampled
masses, and the tidal deformabilities at the two GW170817 masses, for an
arbitrary point of the six-dimensional parameter space. Direct integration
takes tens of seconds per point, so we replace it by neural-network emulators
trained on configurations computed with the full model:
$E_2:\boldsymbol\theta\mapsto(M_{\rm max},R_{\rm max},\log_{10}\rho_{c,\rm max})$,
$E_1:(\boldsymbol\theta,M)\mapsto\log_{10}R$, and
$E_3:(\boldsymbol\theta,M)\mapsto\log_{10}\Lambda$, together with the
turning-point classifier enforcing the hard constraints. 

Inputs are the physical
parameters, with $L_0$ logarithmic. We draw $1.5\times10^5$ parameter points
from a Sobol sequence over the prior. Of these,   $3532$ pass every constraint
and yield a stellar sequence with a turning point. We additionally generate $283$ EOS configurations with $M_{\rm Sk}=0$ to anchor the null limit.  
Each point yields  a coarse sequence in central density, its refined maximum, and the tidal
deformability of every stable configuration.  Close to the fold the maximum
can fall between the top grid points, and such sequences are recomputed on a
three times finer grid. Points with $M_{\rm Sk}=0$ 
are computed with the perfect-fluid equations. We verified that the two
branches join continuously: at fixed mass the relative shifts in $R$ and
$\Lambda$ vanish linearly as $M_{\rm Sk}\to0$. 

Held-out errors, evaluated on
parameter points never used in training, are $0.005\,\Msun$ (rms) in
$M_{\rm max}$ for $M_{\rm max}\ge1.8\,\Msun$, $0.06\,\mathrm{km}$ in $R$, and
$3.1\%$ in $\Lambda$, an order of magnitude below the corresponding measurement
uncertainties; the turning-point classifier is correct for $99\%$ of held-out
points, also for $\alpha>0.03$. Because global statistics do not bound the
error where the limit is decided, we also solved the full model at $303$
points of the final posterior, drawn preferentially near the soliton fold, in
the upper tail of $M_{\rm Sk}$, and near the maximum-mass boundary. There the
emulators deviate by $0.006\,\Msun$ (rms) in $M_{\rm max}$,
$0.03\,\mathrm{km}$ in $R$, and $1.3\%$ in $\Lambda$ (median per-curve rms
errors for the latter two); $2\%$ of the points fail
the tracked-branch turning-point test. All $297$ accepted points have
computed curves covering the entire required mass support, with no
extrapolation. Reweighting the $304$ sampled draws using their recorded
inclusion probabilities, after integrating over the nuisance masses,
changes the subsample's 90\% upper limit from $0.1626$ to
$0.1638\,\Msun$. The shift is $+0.0012\,\Msun$, with a
$0$--$0.0077\,\Msun$ 95\% interval from $2000$ within-stratum bootstrap
replicates; the relative effective sample size is $0.996$.
Refining both mass and mass-ratio quadrature grids from $300$ to $600$ to
$1200$ points changes the pooled shift by less than $10^{-7}\,\Msun$
and every reported $L_0$-bin shift by less than $4\times10^{-5}\,\Msun$.
This finite-sample check uses interpolated full-model curves; its bootstrap
interval does not bound interpolation errors, unsampled regions or the
observational-transfer assumptions. The quoted full-posterior limits remain
emulator-based.

\subsubsection{Sampling}

We sample the posterior and compute the evidence using nested sampling
\cite{skilling/2004,skilling/2006} as implemented in \textsc{dynesty}
\cite{speagle/2020,koposov/2024}, with multi-ellipsoid bounds
\cite{feroz/2009} and random-walk proposals \cite{skilling/2006}. We use $1000$
live points and three independent runs
per configuration (nine for the reference configuration). The null hypothesis $H_0$ fixes $M_{\rm Sk}=0$, in which case
the likelihood does not depend on $L_0$ and that parameter is dropped. The Bayes
factor $B_{10}=Z_1/Z_0$, where $Z_i$ is the likelihood integrated over the
prior under $H_i$, therefore depends on the prior range of $L_0$ through
the additional prior-volume penalty (Occam factor) of $H_1$. We report it
for the default range and for three subranges.  Our principal result is  the
$90\%$ upper limit on $M_{\rm Sk}$ as a function of $L_0$, marginalised over the
EOS.

\subsubsection{Results}\label{sec:obsresults}

\paragraph{Bayes factor.} Table~\ref{tab:obs} lists the evidence ratio for
each configuration. For the reference choice of data we find
$\ln B_{10}=-0.92\pm0.23$, where the uncertainty is the scatter between nine
independent runs. We split this value into a prior-volume term and a data term:
\begin{equation}
\ln B_{10}=\ln\frac{f_1}{f_0}+\ln B_{10}^{\rm data},
\label{eq:Bsplit}
\end{equation}
where the first term is a prior-volume cost. The hard constraints remove part of the
prior before any likelihood is applied, and they remove more under $H_1$,
because the existence bound \eqref{eq:existence} and the turning-point
requirement act only when a soliton is present. The surviving fractions are
$f_0=0.0333$ under $H_0$ and $f_1=0.0104$ under $H_1$, which gives
$\ln(f_1/f_0)=-1.17\pm0.01$.

The second term isolates the data. $B_{10}^{\rm data}$ is the evidence ratio
after both priors are renormalised to the same conditioned support, and we find
$\ln B_{10}^{\rm data}\simeq+0.2\pm0.2$. The negative
total is therefore almost entirely the prior-volume cost, and current
observations neither favour nor disfavour a skyrmion. The baseline and all dataset ablations retain support for the GW
component masses determined by the measured fixed chirp mass, even when the
GW tidal likelihood is omitted. They are therefore conditioned baselines,
not observation-free priors.

The residual dependence of $\ln B_{10}$ on the $L_0$ range, from $-1.49$ for
$L_0\in[0.3,1]\,\mathrm{km}$ to $-0.71$ for $L_0\in[1,3]\,\mathrm{km}$, is the
Occam factor discussed in the sampling procedure.

\paragraph{Upper limit on the soliton mass.} Conditional on the
piecewise-polytropic EOS family, hard consistency cuts, and prior
ranges, the pooled posterior gives $M_{\rm Sk}<0.165\,\Msun$ at $90\%$
credibility. The nine independent reference runs give upper quantiles from
$0.152$ to $0.175\,\Msun$, so the pooled value carries a sampling error of
$0.003\,\Msun$.

\begin{figure}[t]
\centering
\includegraphics[width=\linewidth]{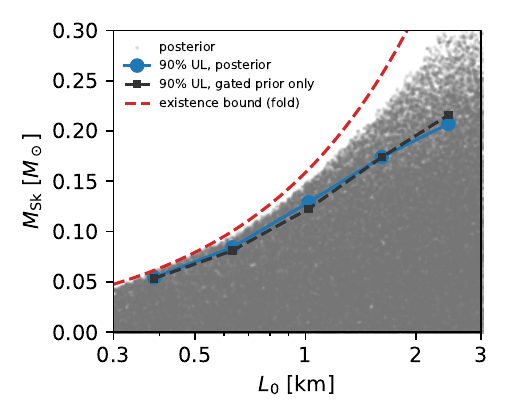}
\caption{Posterior samples in the $(L_0,M_{\rm Sk})$ plane for the reference
configuration (grey), the $90\%$ upper limit on $M_{\rm Sk}$ in bins of $L_0$
from all data (circles) and from the conditioned baseline (squares), and the
existence bound of the static soliton Eq.~\eqref{eq:existence} (dashed). The
existence bound is a property of the model, not a measurement.}
\label{fig:exclusion}
\end{figure}

To see where this limit comes from, Figure~\ref{fig:exclusion} shows the limit as a function of $L_0$
together with two references: the existence bound \eqref{eq:existence}, and the
$90\%$ upper limit of the baseline restricted by the hard cuts and shared GW mass support. Marginally the posterior and constrained-prior limits are $0.165$ and
$0.164\,\Msun$, a difference smaller than the sampling error, and they agree to
within $0.01\,\Msun$ in every $L_0$ bin (Table~\ref{tab:datasets}).
The limit on $M_{\rm Sk}$ is therefore set by
the existence of a static soliton, by the low-density and causality constraints
on the EOS, and by the upper edge of the prior, and not by the
stellar observations. The largest difference, at $L_0\gtrsim2\,\mathrm{km}$
where the fold lies above the prior range, is a marginal tightening from
$0.216$ to $0.207\,\Msun$, comparable to the sampling scatter of that bin.

\paragraph{Opposite pulls of the maximum mass and the tidal deformability.}
Table~\ref{tab:datasets} separates the contributions of the individual data
sets, keeping every hard constraint fixed and removing likelihood terms. A topological soliton lowers the
maximum mass, yet a $2\,\Msun$ star must still be supported, so PSR J0740+6620
alone tightens the marginal limit from $0.164$ to $0.124\,\Msun$. At fixed EOS a
soliton also reduces the radius and tidal deformability of a $1.4\,\Msun$ star, and
the GW170817 measurement mildly prefers this, so it alone loosens the limit to
$0.183\,\Msun$. In combination the two effects largely cancel. Along five
posterior-typical EOSs at $L_0=1.4\,\mathrm{km}$, going from $M_{\rm Sk}=0$ to
$0.04\,\Msun$ raises the prior-averaged GW170817 log-likelihood by
$0.2$--$0.4$, while the PSR J0740+6620 term changes by between $-2.2$ and $0$.
Despite the $\mathcal C^{-5}$ sensitivity of $\Lambda$, the tidal measurement
therefore does not bound $M_{\rm Sk}$ from above.

\paragraph{Robustness.} We now test how robust these conclusions are to the main analysis choices: the PSR J0030+0451 hot-spot model, the smoothing of the GW170817 posterior, and the treatment of the fold.

With the PDT-U and ST+PST analyses  of PSR J0030+0451 the marginal limit tightens to $0.131$ and $0.144\,\Msun$, respectively, below the value of $0.165\,\Msun$ for the reference ST+PDT analysis and the $0.164\,\Msun$ of the conditioned baseline. 
In the  widest-$L_0$ bin the binned
limits differ by up to $0.04\,\Msun$
($0.165\,\Msun$ for PDT-U against $0.207\,\Msun$ for the reference), several
times the per-run sampling scatter of $\approx0.01\,\Msun$ there. At large
$L_0$ the limit depends on which PSR J0030+0451 analysis is adopted. 

A narrower kernel
for GW170817 ($0.7$ times the Scott bandwidth) sharpens the tidal preference
for compact stars and raises the limit from $0.165$ to $0.172\,\Msun$.
The default smoothing shifts the median effective deformability from
$\tilde\Lambda_{50\%}=356$ in the raw samples to $374$, weakening the
preference for compact stars. Because that preference favours a topological soliton,
the default smoothing tightens rather than loosens the combined limit. We treat the bandwidth dependence as a systematic.

Replacing the
turning-point classifier by the $\alpha$ cut alone, the most permissive
treatment of the fold, gives $0.164\,\Msun$ and $\ln B_{10}=-0.98\pm0.24$.
The classifier removes mainly sequences that terminate at the fold, and the
permissive treatment coincides with the reference.

Model selection remains inconclusive across these choices, while the independence of the limit from the data holds only for the reference PSR J0030+0451 analysis.  

\begin{table*}[t]
\caption{Evidence ratio and marginal $90\%$ upper limit on $M_{\rm Sk}$ for the
reference configuration and its variations. $\ln B_{10}$ is the mean over three
runs (nine for the reference) with the scatter between runs; $r_{90}$ is the $90\%$ upper limit of
$M_{\rm Sk}/M_{\rm fold}(L_0)$, with $M_{\rm fold}$ from
Eq.~\eqref{eq:existence}. Variants of the $L_0$ range and of the fold treatment
share the $H_0$ evidence of the reference.}
\label{tab:obs}
\begin{ruledtabular}
\begin{tabular}{lccc}
Configuration & $\ln B_{10}$ & $M_{\rm Sk}^{90\%}\ [\Msun]$ & $r_{90}$\\
\hline
Reference (J0030 ST+PDT \cite{vinciguerra/2024}) & $-0.92\pm0.23$ & $0.165$ & $0.72$\\
J0030 PDT-U \cite{vinciguerra/2024}               & $-1.34\pm0.10$ & $0.131$ & $0.68$\\
J0030 ST+PST \cite{riley/2019}                    & $-1.15\pm0.15$ & $0.144$ & $0.69$\\
GW kernel $0.7\times$ Scott                        & $-1.06\pm0.13$ & $0.172$ & $0.72$\\
Fold: $\alpha$ cut only                            & $-0.98\pm0.24$ & $0.164$ & $0.75$\\
$L_0\in[0.3,1]\,\mathrm{km}$                       & $-1.49\pm0.20$ & $0.088$ & $0.82$\\
$L_0\in[0.5,2]\,\mathrm{km}$                       & $-0.93\pm0.18$ & $0.140$ & $0.74$\\
$L_0\in[1,3]\,\mathrm{km}$                         & $-0.71\pm0.31$ & $0.178$ & $0.64$\\
\end{tabular}
\end{ruledtabular}
\end{table*}

\begin{table*}[t]
\caption{$90\%$ upper limit on $M_{\rm Sk}$ [$\Msun$] in bins of $L_0$ and
marginalised, for the baseline restricted by the hard cuts and shared GW mass support, for
individual data sets, and for all data (reference configuration). The hard cuts and the fixed-chirp-mass GW component support are identical
in every row, including those without the GW tidal likelihood.}
\label{tab:datasets}
\begin{ruledtabular}
\begin{tabular}{lcccccc}
 & \multicolumn{5}{c}{$L_0$ [km]} & \\
Data & $0.3$--$0.5$ & $0.5$--$0.8$ & $0.8$--$1.3$ & $1.3$--$2$ & $2$--$3$ & all\\
\hline
Conditioned baseline & $0.053$ & $0.081$ & $0.123$ & $0.174$ & $0.216$ & $0.164$\\
J0740                   & $0.052$ & $0.080$ & $0.115$ & $0.142$ & $0.160$ & $0.124$\\
J0740 + J0030           & $0.051$ & $0.082$ & $0.117$ & $0.150$ & $0.168$ & $0.132$\\
GW170817                & $0.056$ & $0.084$ & $0.129$ & $0.184$ & $0.234$ & $0.183$\\
All                     & $0.054$ & $0.084$ & $0.129$ & $0.174$ & $0.207$ & $0.165$\\
\end{tabular}
\end{ruledtabular}
\end{table*}

\section{Discussion and conclusions}\label{sec:discussion}

Within the scope of our results, we can answer in the affirmative the question of whether Einstein--Skyrme theory coupled to ordinary baryonic matter produces viable neutron stars within general relativity, in contrast to Einstein--Yang--Mills theory \cite{Martinez:2024gsj}. Coupling to nuclear matter preserves the vacuum verdict in both theories: it does not rescue the EYM configurations, and it neither destabilises the Skyrmion nor displaces the onset of radial instability from the maximum mass, where the marginal mode is a genuine mixture of fluid displacement and soliton fluctuation. Among minimally coupled SU(2) solitons, what decides whether a viable admixed star exists is therefore the existence of a flat-space soliton with its own length scale, which allows the Skyrmion to gravitate weakly inside the star, together with the topological charge that keeps it stable. We have constructed neutron stars with a topological soliton described by the $B=1$
Skyrme hedgehog, coupled to the baryonic fluid through gravity alone, and
followed the model from its action to its observable consequences. The Skyrmion is anisotropic in pressure.
It follows in closed form, Eq.~\eqref{eq:Pi}, from the competition between angular and radial strain.  In every configuration we computed, the soliton is radially over-pressured at every radius. The anisotropy is
confined to the inner few soliton lengths, grows as $x^2$ from the centre and
decays as $x^{-6}$ in the exterior skyrmion profile tail. 

The numerically tracked gravitating-Skyrmion branch ends near a critical
coupling, which gives the cut $M_{\rm Sk}\lesssim0.16\,\Msun\,(L_0/\mathrm{km})$,
Eq.~\eqref{eq:existence}. This cut is nearly independent of the EOS: the
fluid lowers the critical coupling appreciably only at high central density,
and at lower density for larger $L_0$.  Below the bound, the macroscopic effects of the soliton are regular and nearly
universal. The maximum mass falls by $(1.1$--$1.2)\,M_{\rm Sk}$ for
$M_{\rm Sk}<0.1\,\Msun$ for all three anchor EOS, more steeply
for larger solitons, so the soliton removes more than its own mass. %from the maximum.
At fixed mass the star contracts, by up to $0.8\,\mathrm{km}$ at $1.4\,\Msun$
for $M_{\rm Sk}\simeq0.12\,\Msun$, and the tidal deformability decreases. The
decrease in $\Lambda$ is not captured by the explicit $R^5$ factor alone:
about half of the logarithmic change is in $k_2$ (Sec.~\ref{sec:tidalresults}).
The off-shell comparisons in Sec.~\ref{sec:tidalresults} test sensitivity
to the perturbation prescription but do not assign a physical direct-response
fraction to this change.

The radial stability analysis tests the turning-point criterion: the marginal
mode of the coupled fluid--soliton problem sits at the maximum mass point, and at the
extremum of the baryon number, to within $5\times10^{-8}$ in central density,
under the fixed numerical setup, with and without the topological soliton (Sec.~\ref{sec:stability}). The marginal mode is a genuine mixture of fluid
displacement and soliton fluctuation, so the agreement tests the coupled
system rather than its fluid sector alone.

The confrontation with observations is, for now, inconclusive, and in a
specific way. For the reference ST+PDT choice and the approximate observational transfers,
the combined data of PSR J0740+6620, PSR J0030+0451, and
GW170817 give $M_{\rm Sk}<0.165\,\Msun$ at $90\%$ credibility. This limit coincides with the
one already implied by the existence bound and the low-density and causality
constraints, with the same GW mass-support conditioning. Likewise, the Bayes
factor $\ln B_{10}=-0.92\pm0.23$ is explained by the prior volume that these
constraints remove, so the data themselves neither favour nor disfavour a soliton. This does not mean that only a negligible soliton is allowed. Across the three analyses of PSR J0030+0451, solitons with $M_{\rm Sk}$ up to $0.13$--$0.17\,\Msun$ remain consistent with the data; a soliton of this size lowers the maximum mass by about $0.2\,\Msun$, contracts a $1.4\,\Msun$ star by more than half a kilometre, and reduces its tidal deformability by tens of percent. Current observations therefore allow an admixed Skyrmion that changes the star substantially, not just a vanishing one. 

The reason is that the
two signatures of a topological soliton pull in opposite directions relative to the
present data. The lower maximum mass is disfavoured by PSR J0740+6620, which
alone would tighten the limit to $0.12\,\Msun$, while the smaller tidal
deformability is mildly favoured by GW170817, which alone would relax it to
$0.18\,\Msun$. The hadronic parameters absorb what remains. A measurement that
constrains the radius or tidal deformability of the same heavy star whose mass
fixes $M_{\rm max}$, or a tidal measurement of a system more massive than
GW170817, would break this degeneracy most directly.

Several simplifications bound the scope of these results. The Skyrme field is
massless; a pion mass would render the tail exponential and open a spectral
gap, with a scattering continuum above threshold and possible bound modes
below it, and would change the exterior matching of the
tidal problem; we expect it to strengthen the confinement of the soliton
rather than alter the qualitative picture. The EOS is sampled
within the piecewise-polytropic family of Ref.~\cite{Read2009}; a
sound-speed or nonparametric representation would test how much of the
degeneracy with $M_{\rm Sk}$ is a property of that family. The quoted
$M_{\rm Sk}$ is the flat-space soliton mass; the gravitating hidden mass inside
the star is $88$--$99\%$ of it across the configurations we computed. The inference relies on emulators
whose errors are an order of magnitude below the measurement uncertainties,
with a coverage-complete posterior-boundary check giving a
$+0.0012\,\Msun$ shift and a $0$--$0.0077\,\Msun$ bootstrap interval.
This finite-sample check is not a global error bound. The inference excludes configurations whose
sequences terminate at the fold before turning, and relaxing that choice
changes the upper limit by $0.001\,\Msun$. Rotation and finite temperature have not been considered.

The couplings required for a macroscopic soliton, Eqs.~\eqref{eq:fD} and \eqref{eq:eD}, are far from those of the nuclear Skyrme model, $e\simeq5.45$ \cite{Adkins1983}, and from those of the particle-scale dark Skyrmions of Refs.~\cite{Murayama:2009nj,Hamada:2021oqm}. The smallness of $e_D$ is not specific to the Skyrme model; it restates that the soliton is self-gravitating and kilometre sized. The scale $e_Df_D=\hbar c/L_0\simeq2\times10^{-10}\,\mathrm{eV}\,(L_0/\mathrm{km})^{-1}$ plays the role of the boson mass of order $10^{-10}\,\mathrm{eV}$ required by solar-mass boson stars \cite{Kaup1968,Ruffini1969}, and the hierarchy $e_D^{-1}=f_DL_0\sim10^{36}$ between the symmetry-breaking scale and the soliton scale is an input of the effective theory, which the model does not explain. Two consequences follow. Quantum corrections to the soliton are suppressed by powers of $e_D^2$, so the classical treatment is exact for all practical purposes. The quartic term, by contrast, dominates the self-interactions of fields at momenta above $\hbar c/L_0$, and its tree-level amplitudes become of order unity near $\Lambda_*\sim e_D^{1/2}f_D=(f_D\,\hbar c/L_0)^{1/2}$, between $0.1$ and $0.7\,\mathrm{GeV}$ over the allowed region, up to factors of order $\sqrt{4\pi}$. The dark sector is therefore strongly coupled far below $f_D$, although far above the soliton scale, and a microscopic realization of
these couplings would require new dark dynamics at or below $\Lambda_*$.

In the present model the anisotropy, its perturbation dynamics, and its tidal response all follow from a single action, and each can be checked against the others, as the coincidence of the marginal mode with the maximum mass illustrates. Two directions follow naturally: the axial and nonradial spectrum, where the soliton's own degrees of freedom enter as in the radial problem, and a larger observational set, with the radius of massive pulsars and future tidal measurements as the quantities most sensitive to a topological soliton of this kind.

\begin{acknowledgments}
 RVL was supported by INCT-FNA (Instituto Nacional de Ci\^encia e Tecnologia, F\'{\i}sica Nuclear e Aplica\c c\~oes), research Project No.~464898/2014-5, and acknowledges support from Coordenação de Aperfeiçoamento de Pessoal de Nível Superior (CAPES), Fundação de Amparo à Pesquisa do Estado do Rio de Janeiro (FAPERJ), and Conselho Nacional de Desenvolvimento Científico e Tecnológico (CNPq). AC and JFR-R acknowledge the financial support from the internal grants of Vicerrectoria de Ciencia, Tecnología e Innovación (VCTI-Universidad Antonio Nari\~no) for the projects ``\emph{Efectos de cosmologías no estándar en la detección del fondo difuso de neutrinos de supernovas (DSNB)}'' 2025-205 and ``\emph{Fenomenología de campos vectoriales en regímenes extremos: De estrellas de neutrones a escalas cosmológicas}'' 2026-223.
\end{acknowledgments}

\section*{DATA AVAILABILITY}
The code and data that support the findings of this study are available from
the corresponding author upon reasonable request.
\appendix

\section{Radial perturbation coefficients}\label{app:radial}

We give here the coefficients suppressed in Eq.~\eqref{eq:dF} and two checks
on the coupled perturbation system. Define
\begin{align}
Q_0&\equiv x^2+2\sin^2F_0,
&s_0&\equiv\frac{\sin^2F_0}{x^2},\nonumber\\
u_0&\equiv NF_0'^2,
&B_0&\equiv1+s_0+u_0 .
\label{eq:appdefs}
\end{align}

Direct linearisation of Eq.~\eqref{eq:Fdyn} gives
\begin{align}
\mathcal D[\delta F]&=\mathcal V_F\,\delta F,
\label{eq:Dexplicit}\\
\mathcal V_F&=2AB_0\cos(2F_0)
+A\frac{\sin^2(2F_0)}{x^2}
\nonumber\\
&\quad-\left[2ANF_0'\sin(2F_0)\right]',
\label{eq:VFexplicit}
\end{align}
and the metric source is
\begin{multline}
\mathcal S[\delta\nu,\delta\lambda]=-\left[Q_0ANF_0'(\delta\nu-\delta\lambda)\right]'\\
+A\sin 2F_0\left[B_0\,\delta\nu+(1+s_0-u_0)\,\delta\lambda\right].
\label{eq:Sraw}
\end{multline}

Expanding the derivative and using Eq.~\eqref{eq:Feq} gives 
\begin{multline}
\mathcal S
=-Q_0ANF_0'(\delta\nu-\delta\lambda)' 
+2(1+s_0)A\sin(2F_0)\delta\lambda
\label{eq:Sexplicit}
\end{multline}

Only the difference
$(\delta\nu-\delta\lambda)'$ then enters. The terms proportional to $\delta F'$
outside the principal part cancel: varying $Q_0$ in the radial flux contributes
$-2ANF_0'\sin(2F_0)\delta F'$, while varying the radial strain in the potential
contributes the opposite term. Thus $\mathcal D$ is a local potential, as
required for the self-adjoint form of Eq.~\eqref{eq:dF}.

\paragraph{Matter displacement and metric constraints.}
The linearised baryon-number conservation \eqref{eq:baryonpert}
gives the Lagrangian density perturbation
$\Delta n_0/n_0=-[\xi'+(2/x+\lambda_0')\xi+\delta\lambda]$. For the barotropic
EOS this fixes the Lagrangian pressure perturbation, and the Eulerian one,
\begin{align}
\Delta\tilde p&=-\Gamma_{\rm ad}\tilde p\left[\xi'+\left(\frac{2}{x}+\lambda_0'\right)\xi+\delta\lambda\right],\nonumber\\
\delta\tilde p&=\Delta\tilde p-\xi\tilde p_0',
\label{eq:Deltap}
\end{align}
with $\delta\tilde\varepsilon=\delta\tilde p/c_s^2$ and $\tilde p_0'=-(\tilde\varepsilon+\tilde p)\nu_0'$. The metric perturbations are fixed
by two Einstein equations, with $\delta\lambda$ given by the momentum
constraint \eqref{eq:mom}. The $xx$ component, $\delta G^x{}_x=2\alpha\,\delta T^x{}_x$ with
$\delta T^x{}_x=\delta\tilde p+\delta\tilde p_r^{\rm Sk}$, is first order in $\delta\nu$ and gives
\begin{align}
\delta\nu'&=\left(2\nu_0'+\frac1x\right)\delta\lambda+\frac{\alpha x}{N}\left(\delta\tilde p+\delta\tilde p_r^{\rm Sk}\right),\nonumber\\
\delta\tilde p_r^{\rm Sk}&=(u_0-1-s_0)\frac{\sin 2F_0}{x^2}\,\delta F\nonumber\\
&\quad+(1+2s_0)\left(NF_0'\,\delta F'-u_0\,\delta\lambda\right),
\label{eq:dnu}
\end{align}
where the second line is the linearisation of Eq.~\eqref{eq:prSk} with
$u=e^{-2\lambda}F'^2$ and $\delta s=\sin 2F_0\,\delta F/x^2$. The perturbed
fluid equation $\delta(\nabla_\mu T^{\mu}{}_{x})_{\rm fl}=0$, written for the Lagrangian pressure, is
\begin{multline}
\Delta\tilde p'=\left(\xi\tilde p_0'\right)'
-\nu_0'\left(1+c_s^{-2}\right)\delta\tilde p
-(\tilde\varepsilon+\tilde p)\,\delta\nu'\\
+\omega^2(\tilde\varepsilon+\tilde p)\,e^{2(\lambda_0-\nu_0)}\,\xi .
\label{eq:Euler}
\end{multline}
The soliton enters the fluid equation only through $\delta\lambda$ in Eq.~\eqref{eq:Deltap}
and through $\delta\nu'$, and the fluid enters the soliton equation only through
$\delta\lambda$ and $\delta\nu'-\delta\lambda'$ in Eq.~\eqref{eq:Sexplicit}. The derivative needed
there follows from Eq.~\eqref{eq:mom},
\begin{multline}
\delta\lambda'=\frac{\delta\lambda}{x}+\alpha x\Big\{\left[(1+2s_0)F_0'\right]'\delta F
+(1+2s_0)F_0'\,\delta F'\\
-\Big[\frac{\tilde\varepsilon+\tilde p}{N}\Big]'\xi
-\frac{\tilde\varepsilon+\tilde p}{N}\,\xi'\Big\}.
\label{eq:dlamp}
\end{multline}

\paragraph{Integrated system.}
Define
$\mathcal E_\xi\equiv\Delta\tilde p'-(\xi\tilde p_0')'+\nu_0'(1+c_s^{-2})\delta\tilde p+(\tilde\varepsilon+\tilde p)\delta\nu'$
and $\mathcal E_F\equiv-(Q_0AN\,\delta F')'+\mathcal V_F\,\delta F+\mathcal S$. With
$\xi=x\zeta$, Eqs.~\eqref{eq:dF} and \eqref{eq:Euler} take the form of
Eq.~\eqref{eq:evp},
\begin{equation}
\begin{pmatrix}x\,\mathcal E_\xi\\ \mathcal E_F\end{pmatrix}
=\omega^2
\begin{pmatrix}x^2(\tilde\varepsilon+\tilde p)\,e^{2(\lambda_0-\nu_0)}&0\\
0&Q_0/(AN)\end{pmatrix}
\begin{pmatrix}\zeta\\ \delta F\end{pmatrix}.
\label{eq:LW}
\end{equation}
The left-hand column is the operator $\mathbb{L}$ of Eq.~\eqref{eq:evp} and the matrix is $\mathcal W$.
It is diagonal because neither $\delta\lambda$ nor $\delta\nu'$ contains $\omega$.
The numerical solution advances the four functions
$(\xi,\Delta\tilde p,\delta F,\delta F')$ together with the background \eqref{eq:firstorder}:
\begin{align}
\xi'&=-\left(\frac2x+\lambda_0'\right)\xi-\delta\lambda-\frac{\Delta\tilde p}{\Gamma_{\rm ad}\tilde p},\nonumber\\
\Delta\tilde p'&=\text{Eq.~\eqref{eq:Euler}},\qquad
(\delta F)'=\delta F',\nonumber\\
\delta F''&=\frac{\mathcal V_F\,\delta F+\mathcal S-(Q_0AN)'\,\delta F'}{Q_0AN}
-\frac{\omega^2}{A^2N^2}\,\delta F ,
\label{eq:radsystem}
\end{align}
in which $\delta\lambda$, $\delta\lambda'$, $\delta\nu'$ and $\Delta\tilde p$ are evaluated from
Eqs.~\eqref{eq:mom}, \eqref{eq:dlamp}, \eqref{eq:dnu} and \eqref{eq:Deltap},
and $\xi'$ in Eq.~\eqref{eq:dlamp} is the first line of Eq.~\eqref{eq:radsystem}. The use of $\Delta\tilde p$ instead of $\xi'$
as the second fluid variable is the choice that keeps the system regular at the
EOS breakpoints, where $\Gamma_{\rm ad}$ is discontinuous. The regular centre data are
$(\xi,\xi',\delta F,\delta F')=(x_0,1,0,0)$ and $(0,0,x_0,1)$ at $x_0=10^{-3}$,
with $\Delta\tilde p(x_0)$ from Eq.~\eqref{eq:Deltap}. Beyond the surface
$\tilde\varepsilon=\tilde p=0$, $\xi$ and $\Delta\tilde p$ are no longer advanced, the fluid term in $\delta\lambda$ drops out, and only $\delta F$ is integrated.

As a first check, set $F_0\equiv0$ and consistently choose $\delta F=0$.
Then $\delta T^{\rm Sk}_{\mu\nu}=0$, Eq.~\eqref{eq:Sexplicit} vanishes, and the
remaining metric--fluid equations reduce to the usual Chandrasekhar equation.
In the variable
\begin{equation}
\chi\equiv x^2e^{-\nu_0}\xi=x^3e^{-\nu_0}\zeta,
\qquad
\Gamma_{\rm ad}\equiv\frac{\tilde\varepsilon+\tilde p}{\tilde p}
\frac{\dd\tilde p}{\dd\tilde\varepsilon},
\label{eq:chi}
\end{equation}
it reads
\begin{equation}
\left(\mathcal P_{\rm fl}\chi'\right)'
+\left(\mathcal Q_{\rm fl}+\omega^2\mathcal W_{\rm fl}\right)\chi=0,
\label{eq:Chandra}
\end{equation}
where
\begin{align}
\mathcal P_{\rm fl}&=\frac{\Gamma_{\rm ad}\tilde p}{x^2}
e^{\lambda_0+3\nu_0},
\nonumber\\
\mathcal W_{\rm fl}&=\frac{\tilde\varepsilon+\tilde p}{x^2}
e^{3\lambda_0+\nu_0},
\nonumber\\
\mathcal Q_{\rm fl}&=\frac{e^{\lambda_0+3\nu_0}}{x^2}
\left[\frac{\tilde p'^2}{\tilde\varepsilon+\tilde p}
-\frac{4\tilde p'}{x}
-2\alpha e^{2\lambda_0}\tilde p
(\tilde\varepsilon+\tilde p)\right].
\label{eq:Chandracoeff}
\end{align}
The factor $2\alpha$ in the last term is the dimensionless form of $8\pi G$.
Equations \eqref{eq:Chandra}--\eqref{eq:Chandracoeff}, together with a finite
$\chi/x^3$ at the origin and $\Delta\tilde p=0$ at the surface, are precisely
the perfect-fluid radial pulsation problem.

The zero-frequency check is most transparent without expanding the remaining
constraint equations. Let $q$ label a family of background solutions at fixed
hidden couplings, EOS, and topological sector, as in Sec.~\ref{sec:turning}, and write
\begin{equation}
\delta_q Y\equiv\frac{\partial Y_0}{\partial q}\,\delta q,
\qquad
Y_0\in\{F_0,\nu_0,\lambda_0,
\tilde p_0,\tilde\varepsilon_0\}.
\label{eq:seqvar}
\end{equation}
Differentiating the background field equations with respect to $q$ gives, in
particular,
\begin{equation}
\left(Q_0A_0N_0\delta_qF'\right)'
-\mathcal D[\delta_qF]
-\mathcal S[\delta_q\nu,\delta_q\lambda]=0,
\label{eq:zerocheck}
\end{equation}
which is Eq.~\eqref{eq:dF} at $\omega=0$. The differentiated Einstein and
hydrostatic equations similarly give the zero-frequency metric--fluid
equations. Hence the static linearised operator annihilates the tangent to the
equilibrium family pointwise.

There is an important qualification when this formal tangent is interpreted as
a physical radial mode. If $n_0$ is the fluid baryon density, its displacement
must obey the linearised number-conservation identity
\begin{equation}
\delta_q n_0=-\frac{e^{-\lambda_0}}{x^2}
\left(x^2e^{\lambda_0}n_0\xi_q\right)'
-n_0\delta_q\lambda,
\label{eq:baryonpert}
\end{equation}
as well as $\Delta_q\tilde p=0$ at the moving surface. A generic sequence
tangent changes the total baryon number and therefore cannot satisfy both
global endpoint conditions with a regular $\xi_q$. It becomes an admissible
zero mode only at
the baryon-number extremum \eqref{eq:Nbturn}, with $N_{\rm b}$ defined in
Eq.~\eqref{eq:Nb}.
For a cold one-parameter EOS the first law along the equilibrium family is
$\dd M=\mu_\infty\dd N_{\rm b}$ at fixed Skyrme charge $B=1$, with
$\mu_\infty=e^{\nu_0}(\varepsilon+p)/n_0$ constant through the
fluid; along the SLy sequences of Sec.~\ref{sec:stability} it holds
numerically to $5\times10^{-8}$. Thus the baryon
extremum in Eq.~\eqref{eq:Nbturn} coincides with $\dd M/\dd q=0$, recovering the
turning-point condition and clarifying why the sequence tangent is a physical
marginal mode only at that point.

\section{Quadrupolar perturbation coefficients}\label{app:tidal}

We collect the components of the perturbed field equations that make up the
system $\mathcal T$ of Eq.~\eqref{eq:l2system}. Throughout, $K$ is the angular
metric function of Eq.~\eqref{eq:l2metric}, $W=F\eta$, $s$ and $u$ are the
strains of Eq.~\eqref{eq:us}, and the common factor $Y_{2m}$ (or
$\partial_\theta Y_{2m}$ for the mixed component) is omitted. All expressions
were generated symbolically. Using the dimensionless strain tensor introduced
in Sec.~\ref{sec:energy}, the Skyrme stress tensor was obtained from
$\mathcal K_{\mu\nu}=\partial_\mu\tilde F\partial_\nu\tilde F
+\sin^2\!\tilde F\,\partial_\mu\hat n^a\partial_\nu\hat n^a$, the pullback of
the metric of $S^3$, in terms of which
$\tilde{\mathcal L}=-\tfrac12\mathcal K-\tfrac14(\mathcal K^2-
\mathcal K_{\mu\nu}\mathcal K^{\mu\nu})$ and
$\tilde T_{\mu\nu}=\mathcal K_{\mu\nu}+\mathcal K\mathcal K_{\mu\nu}
-\mathcal K_{\mu\alpha}\mathcal K_\nu^{\ \alpha}+g_{\mu\nu}\tilde{\mathcal L}$,
with $\mathcal K=\mathcal K^\mu_{\ \mu}$. The perturbation then enters only
through $\delta\mathcal K_{\mu\nu}$ and the perturbed metric.

\paragraph{Skyrme stress tensor.} With
$\mathcal Q\equiv sK-\delta F\sin2F/x^2+6s\eta$,
\begin{align}
\delta\tilde T^t_{\ t}&=\tfrac12H_2u(1+2s)-(1+2s)NF'\delta F'
\notag\\
&\quad+(1+s+u)\,\mathcal Q,
\label{eq:dTtt}\\
\delta\tilde T^x_{\ x}&=-\tfrac12H_2u(1+2s)+(1+2s)NF'\delta F'
\notag\\
&\quad+(1+s-u)\,\mathcal Q,
\label{eq:dTxx}\\
\delta\tilde T_{x\theta}&=(1+s)\left(F'\delta F+\eta'\sin^2\!F\right),
\label{eq:dTxtheta}\\
\Sigma_{\rm Sk}&=2(1+u)\,\eta\sin^2\!F .
\label{eq:SigmaSk}
\end{align}
The traceless source \eqref{eq:SigmaSk} depends on the tilt $\eta$ alone: a
perturbation of the chiral angle at fixed direction field preserves the
tangential isotropy of the hedgehog. It is regular in the tail, where
$\eta\sin^2\!F=W\sin^2\!F/F\to WF$. The mixed component
\eqref{eq:dTxtheta} has no counterpart for a perfect fluid at rest, whose
stress tensor is diagonal.

\paragraph{Einstein equations.} The field equations are
$\delta G^\mu_{\ \nu}=2\alpha\,\delta\tilde T^\mu_{\ \nu}$, the coupling being
fixed by requiring the background components $G^t_{\ t}$ and
$G^t_{\ t}-G^x_{\ x}$ to reproduce Eqs.~\eqref{eq:meq} and \eqref{eq:Aeq}
exactly. The traceless tangential component gives Eq.~\eqref{eq:H0H2}. The
$x\theta$ component reads
\begin{multline}
\tfrac14\Big[(H_2-H_0)\Big(\frac{N'}{N}+\frac{2A'}{A}\Big)-2H_0'-2K'
+\frac{2(H_0+H_2)}{x}\Big]\\
=2\alpha(1+s)\left(F'\delta F+\eta'\sin^2\!F\right),
\label{eq:Gxtheta}
\end{multline}
and fixes $K'$ algebraically; for a perfect fluid it reduces to
$K'=-H_0'-H_0(N'/N+2A'/A)$. The $tt$ and $xx$ components are
\begin{align}
\delta G^t_{\ t}&=\frac{1}{x^2}\Big[x^2NK''+\tfrac12x^2N'K'+3xNK'\nonumber\\
&\qquad-xN'H_2-xNH_2'-(N+3)H_2-2K\Big],\label{eq:Gtt}\\
\delta G^x_{\ x}&=\tfrac12N'K'+\frac{NA'}{A}K'+\frac{N}{x}\left(H_0'+K'\right)
\nonumber\\
&\quad-\Big(\frac{N'}{x}+\frac{2NA'}{xA}\Big)H_2
-\frac{3H_0+NH_2+2K}{x^2},\label{eq:Gxx}
\end{align}
with the fluid contributing $-\delta\tilde\varepsilon$ and $\delta\tilde p$ to
the right-hand sides of the $tt$ and $xx$ equations. The $\theta$ component of
the perturbed conservation law of the fluid gives
\begin{equation}
\delta\tilde p=-\tfrac12(\tilde\varepsilon+\tilde p)H_0,
\qquad
\delta\tilde\varepsilon=\delta\tilde p\,\frac{\dd\tilde\varepsilon}{\dd\tilde p},
\label{eq:dpfluid}
\end{equation}
and its $x$ component is then satisfied identically by virtue of the
background equation \eqref{eq:TOV}.

\paragraph{Soliton equations.} The equations for $(\delta F,W)$ follow from the
Euler--Lagrange equations of the second-order action with the angular
integration performed exactly. The metric perturbation enters the $W$ equation
through the term
\begin{equation}
\mathcal S_W=\frac{6Ax^2s}{5F}\Big[H_0(1+s+u)+H_2(1+s-u)-2sK\Big].
\label{eq:SW}
\end{equation}

The equations for $(\delta F,W)$ follow from varying
$S_{\rm Sk}=\int\!\dd^4x\,\sqrt{-g}\,\tilde{\mathcal L}_{\rm Sk}$ in the coordinates
$\bm\pi=P\,\hat r+W\,\hat\theta$ of Sec.~\ref{sec:l2skyrme}, with
$P=F(x)+\delta F(x)Y_{2m}$ and $W\to W(x)\,\partial_\theta Y_{2m}$, and the metric of
Eq.~\eqref{eq:l2metric}. With $z=P^2+W^2$ and the components of $\partial_\mu\bm\pi$ in the local
isovector frame,
\begin{align}
v_a&=(\partial_aP,\ \partial_aW,\ 0),\qquad a\in\{t,x\},\nonumber\\
v_\theta&=(\partial_\theta P-W,\ P+\partial_\theta W,\ 0),\nonumber\\
v_\varphi&=(0,\ 0,\ P\sin\theta+W\cos\theta),
\label{eq:vframe}
\end{align}
the strain tensor, i.e.\ the pullback of the $S^3$ metric with chiral angle $\sqrt z$, is
\begin{multline}
\mathcal K_{\mu\nu}=\frac{w_\mu w_\nu}{z}+\frac{\sin^2\!\sqrt z}{z}\left(v_\mu\!\cdot\!v_\nu-\frac{w_\mu w_\nu}{z}\right),\\
w_\mu\equiv P\,v_\mu^{1}+W\,v_\mu^{2},
\label{eq:Kpw}
\end{multline}
which for $W=0$, $P=F(x)$ reduces to $\mathcal K_{xx}=F'^2$, $\mathcal K_{\theta\theta}=\sin^2\!F$.
The Lagrangian density is $\mathsf L=\sqrt{-g}\,\tilde{\mathcal L}_{\rm Sk}$ with
$\tilde{\mathcal L}_{\rm Sk}=-\tfrac12\mathcal K-\tfrac14(\mathcal K^2-\mathcal K_{\mu\nu}\mathcal K^{\mu\nu})$
and $\sqrt{-g}=Ax^2\sin\theta\,[(1+H_0Y_{2m})(1+H_2Y_{2m})]^{1/2}(1+KY_{2m})$ to the order needed.
At zeroth order in the perturbation the $P$ equation is the background equation \eqref{eq:Feq}.
At first order the $P$ and $W$ equations are proportional to $Y_{2m}\sin\theta$ and
$\partial_\theta Y_{2m}\sin\theta$ respectively, so the angular dependence factors out and leaves two
radial equations $\mathcal E_P=0$ and $\mathcal E_W=0$. They are equivalently the Euler--Lagrange
equations of the quadratic action $S_2=\tfrac12\delta^2S_{\rm Sk}$ integrated over the sphere, using
$\int Y_{2m}^2\sin\theta\,\dd\theta=2/5$ and $\int(\partial_\theta Y_{2m})^2\sin\theta\,\dd\theta=12/5$ (for the real harmonic $m=0$). The
operators are linear and second order in $(\delta F,W)$, with coefficients built from $F$,
$A$, $N$ and their derivatives, and are sourced by $(H_0,H_2,K)$; $\mathcal E_W$ contains $W''$ but neither $\delta F''$ nor
first derivatives of the metric amplitudes, while $\mathcal E_P$ contains no $W''$. The metric source of
$\mathcal E_W$ is Eq.~\eqref{eq:SW}.

\paragraph{Integration.} For a perfect fluid, eliminating $K$ between
Eqs.~\eqref{eq:Gxtheta} and \eqref{eq:Gxx} and demanding consistency with
$K'$ yields the familiar second-order master equation for $H_0$. With the
soliton present the eliminated equation is too large to be useful, and its
evaluation near the centre suffers severe cancellation. We therefore integrate
the unreduced first-order system for $(H_0,K,\delta F,\delta F',W,W')$,
solving Eqs.~\eqref{eq:Gxtheta}, \eqref{eq:Gxx} and the two soliton equations
simultaneously for $(H_0',K',\delta F'',W'')$ at each step, with $H_2$
eliminated through Eq.~\eqref{eq:H0H2}. The initial value of $K$ is projected
onto the algebraic constraint.

\paragraph{Checks.} The expressions above satisfy the following. (i) Built
from $\mathcal K_{\mu\nu}$, the background stress tensor reproduces
Eqs.~\eqref{eq:rhoSk}--\eqref{eq:ptSk} with zero residual. (ii) Setting the
metric perturbation to zero in the metric-coupled soliton equations returns the
independently derived fixed-background equations exactly. (iii) The
linearised Bianchi identity $\nabla_\mu\delta G^\mu_{\ \theta}=0$ holds
identically for the perturbed flat background. (iv) The Newtonian limit $g_{tt}=-(1+2\Phi)$,
$g_{ij}=(1-2\Phi)\delta_{ij}$ with harmonic $\Phi\propto x^2Y_{2m}$ solves all
four vacuum components, and only with $H_2=-H_0$. (v) For $F\equiv0$ every
Skyrme source vanishes identically, and in the Schwarzschild exterior the
perfect-fluid master equation becomes
$x^2(x-2\alpha M)^2H_0''+2x(x-2\alpha M)(x-\alpha M)H_0'
-(6x^2-12\alpha Mx+4\alpha^2M^2)H_0=0$, the standard exterior $\ell=2$
equation, with the flat-space limit $x^2H_0''+2xH_0'-6H_0=0$. (vi) The
indicial exponents of $\delta F$ are $\{1,3,-2,-4\}$ at both the centre and
the tail, the massless multipole pairs of $\ell=1$ and $\ell=3$ ($W$ carries
one power less at the centre). (vii)
Numerically, at fixed mass the radius and tidal deformability obtained with
the soliton join those of the perfect-fluid calculation continuously, with
relative differences that vanish linearly as $M_{\rm Sk}\to0$.

\bibliographystyle{apsrev4-2}
\bibliography{bibliography}

\end{document}